\documentclass[11pt,longbibliography,notitlepage,tightenlines,nofootinbib,superscriptaddress]{revtex4-2}

\usepackage{newpxtext,newpxmath}

\usepackage[utf8]{inputenc}
\usepackage{amsthm}
\usepackage{amssymb}
\usepackage{amsmath}
\usepackage{bbold}
\usepackage{bbm}
\usepackage[pdftex]{hyperref}
\usepackage{braket}
\usepackage{dsfont}
\usepackage{mathdots}
\usepackage{mathtools}
\usepackage{enumerate}
\usepackage[shortlabels]{enumitem}
\usepackage{csquotes}
\usepackage{stmaryrd}
\usepackage[cal=boondox]{mathalfa}
\usepackage{graphicx}
\usepackage{stackengine}
\usepackage{scalerel}
\usepackage{tensor}
\usepackage{array}
\usepackage{makecell}
\newcolumntype{x}[1]{>{\centering\arraybackslash}p{#1}}
\usepackage{tikz}
\usepackage{pgfplots}
\usetikzlibrary{shapes.geometric, shapes.misc, positioning, arrows, arrows.meta, decorations.pathreplacing, decorations.pathmorphing, patterns, angles, quotes, calc}
\usepackage{booktabs}
\usepackage{xfrac}
\usepackage{siunitx}
\usepackage{centernot}
\usepackage{comment}
\usepackage{chngcntr}
\usepackage[justification=justified,format=plain]{caption}
\usepackage{subcaption}
\usepackage{ragged2e}

\newtheorem{thm}{Theorem}
\newtheorem*{thm*}{Theorem}
\newtheorem{prop}[thm]{Proposition}
\newtheorem*{prop*}{Proposition}
\newtheorem{lemma}[thm]{Lemma}
\newtheorem*{lemma*}{Lemma}

\newtheorem*{cor*}{Corollary}

\newtheorem*{cj*}{Conjecture}

\newtheorem*{Def*}{Definition}

\newtheorem*{question*}{Question}

\newtheorem*{problem*}{Problem}

\makeatletter
\def\thmhead@plain#1#2#3{%
  \thmname{#1}\thmnumber{\@ifnotempty{#1}{ }\@upn{#2}}%
  \thmnote{ {\the\thm@notefont#3}}}
\let\thmhead\thmhead@plain
\makeatother

\theoremstyle{definition}

\makeatletter
\newcommand{\manualifempty}[3]{%
  \edef\@tempa{#1}%
  \ifx\@tempa\@empty
    #2%
  \else
    #3%
  \fi
}
\makeatother

\makeatletter
\newtheoremstyle{manualstyle}
  {3pt}{3pt}{\itshape}{}{\bfseries}{.}{ }{}

\theoremstyle{manualstyle}

\newtheorem{manualthminner}{Theorem}

\newtheorem{manualpropinner}{Proposition}
\newenvironment{manualprop}[1]{%
  \def\@tempa{#1}%
  \ifx\@tempa\@empty
    \renewcommand{\themanualpropinner}{\unskip}%
  \else
    \renewcommand{\themanualpropinner}{#1}%
  \fi
  \begin{manualpropinner}
}{\end{manualpropinner}}

\newtheorem{manuallemmainner}{Lemma}

\newtheorem{manualcorinner}{Corollary}

\makeatother

\newcommand{\bb}{\begin{equation}\begin{aligned}\hspace{0pt}}
\newcommand{\bbb}{\begin{equation*}\begin{aligned}}
\newcommand{\ee}{\end{aligned}\end{equation}}
\newcommand{\eee}{\end{aligned}\end{equation*}}

\newcommand{\leqt}[1]{\stackrel{\mathclap{\scriptsize \mbox{#1}}}{\leq}}

\newcommand{\ketbra}[1]{\ket{#1}\!\!\bra{#1}}

\newcommand{\ketbraa}[2]{\ket{#1}\!\!\bra{#2}}

\newcommand{\prodno}{\prod\nolimits}

\renewcommand{\epsilon}{\varepsilon}

\newcommand{\id}{\mathds{1}}
\newcommand{\R}{\mathds{R}}

\newcommand{\E}{\mathds{E}}

\newcommand{\sep}{\mathrm{SEP}}

\DeclareMathOperator{\Tr}{Tr}
\DeclareMathOperator{\rk}{rk}

\DeclareMathOperator{\cone}{cone}

\DeclareMathAlphabet{\pazocal}{OMS}{zplm}{m}{n}

\DeclareMathOperator{\supp}{supp}

\DeclareMathOperator{\diag}{diag}

\newcommand{\NN}{\pazocal{N}}
\newcommand{\EE}{\pazocal{E}}

\newcommand{\D}{\pazocal{D}}

\newcommand{\lsmatrix}{\left(\begin{smallmatrix}}
\newcommand{\rsmatrix}{\end{smallmatrix}\right)}

\newcommand{\rel}[3]{#1\big(#2\,\big\|\,#3\big)}
\newcommand{\Rel}[3]{#1\Big(#2\,\Big\|\,#3\Big)}

\stackMath

\stackMath

\makeatletter
\newcommand*\rel@kern[1]{\kern#1\dimexpr\macc@kerna}
\newcommand*\widebar[1]{%
  \begingroup
  \def\mathaccent##1##2{%
    \rel@kern{0.8}%
    \overline{\rel@kern{-0.8}\macc@nucleus\rel@kern{0.2}}%
    \rel@kern{-0.2}%
  }%
  \macc@depth\@ne
  \let\math@bgroup\@empty \let\math@egroup\macc@set@skewchar
  \mathsurround\z@ \frozen@everymath{\mathgroup\macc@group\relax}%
  \macc@set@skewchar\relax
  \let\mathaccentV\macc@nested@a
  \macc@nested@a\relax111{#1}%
  \endgroup
}

\counterwithin*{equation}{part}
\counterwithin*{thm}{part}
\counterwithin*{figure}{part}

\tikzset{meter/.append style={draw, inner sep=10, rectangle, font=\vphantom{A}, minimum width=30, line width=.8, path picture={\draw[black] ([shift={(.1,.3)}]path picture bounding box.south west) to[bend left=50] ([shift={(-.1,.3)}]path picture bounding box.south east);\draw[black,-latex] ([shift={(0,.1)}]path picture bounding box.south) -- ([shift={(.3,-.1)}]path picture bounding box.north);}}}
\tikzset{roundnode/.append style={circle, draw=black, fill=gray!20, thick, minimum size=10mm}}
\tikzset{squarenode/.style={rectangle, draw=black, fill=none, thick, minimum size=10mm}}

\definecolor{Blues5seq1}{RGB}{239,243,255}
\definecolor{Blues5seq2}{RGB}{189,215,231}
\definecolor{Blues5seq3}{RGB}{107,174,214}
\definecolor{Blues5seq4}{RGB}{49,130,189}
\definecolor{Blues5seq5}{RGB}{8,81,156}

\definecolor{Greens5seq1}{RGB}{237,248,233}
\definecolor{Greens5seq2}{RGB}{186,228,179}
\definecolor{Greens5seq3}{RGB}{116,196,118}
\definecolor{Greens5seq4}{RGB}{49,163,84}
\definecolor{Greens5seq5}{RGB}{0,109,44}

\definecolor{Reds5seq1}{RGB}{254,229,217}
\definecolor{Reds5seq2}{RGB}{252,174,145}
\definecolor{Reds5seq3}{RGB}{251,106,74}
\definecolor{Reds5seq4}{RGB}{222,45,38}
\definecolor{Reds5seq5}{RGB}{165,15,21}

\allowdisplaybreaks

\usepackage[most,breakable]{tcolorbox}
\makeatletter

\def\boxed@gobegin#1{\def\@tempa{#1}\def\@tempb{orange}\ifx\@tempa\@tempb\begin{tcolorbox}[colback=red!15,colframe=orange!70,breakable,enhanced]\else\begin{tcolorbox}[colback=Blues5seq1,colframe=Blues5seq5,breakable,enhanced]\fi}
\def\boxed@gobegin@empty{\begin{tcolorbox}[colback=Blues5seq1,colframe=Blues5seq5,breakable,enhanced]}
\makeatother

\pgfplotsset{compat=1.18}
\makeatletter
\AtBeginDocument{\long\def\@makecaption#1#2{\par\vskip\abovecaptionskip\begingroup\small\rmfamily\justifying\noindent\@make@capt@title{#1}{#2}\par\endgroup\vskip\belowcaptionskip}}
\makeatother
\hypersetup{colorlinks=true,linkcolor=Blues5seq5,citecolor=Blues5seq5,urlcolor=Blues5seq5,
pdftitle={Single-letter quantum capacity of low-noise channels}, pdfauthor={Sujeet Bhalerao, Ludovico Lami, Felix Leditzky, Debbie Leung, Francesco Anna Mele, Graeme Smith, Marco Tomamichel}}

\renewcommand{\id}{\mathrm{id}}
\renewcommand{\E}{\mathcal{E}}
\renewcommand{\D}{\mathcal{D}}
\renewcommand{\R}{\mathcal{R}}
\renewcommand{\EE}{\mathbb{E}}
\providecommand{\A}{\mathcal{A}}

\providecommand{\ot}{\otimes}
\providecommand{\ic}{I_{\mathrm{c}}}

\providecommand{\head}[1]{\par\medskip\noindent\textbf{#1.}\enspace}
\providecommand{\eps}{\varepsilon}
\newtcolorbox{mainresult}{enhanced,breakable=false,colback=Blues5seq1,colframe=Blues5seq5,boxrule=1.2pt,arc=1.5mm,left=8pt,right=8pt,top=4pt,bottom=4pt,before skip=10pt,after skip=10pt}

\renewcommand{\leqt}[1]{\stackrel{\mathclap{\mbox{\scriptsize #1}}}{\leq}}

\makeatletter
\newcommand{\compactcontents}{%
  \par\vspace{0.9\baselineskip}\begingroup
  \setcounter{tocdepth}{1}%
  \def\toc@@font{\fontsize{9.5pt}{11.3pt}\selectfont}\toc@@font%
  \def\l@f@section{\addpenalty{\@secpenalty}\addvspace{0.5pt}}%
  \let\l@subsection\@gobbletwo
  \let\l@subsubsection\@gobbletwo
  \let\appendix\appendix@toc
  \noindent\textbf{Contents}\par\smallskip
  \@starttoc{toc}%
  \par\endgroup}
\makeatother
\makeatletter
\AtBeginDocument{\immediate\write\@auxout{\string\citation{lowNoiseBibControl}}}
\makeatother

\begin{document}

\title{Single-letter quantum capacity of low-noise channels}

\author{Sujeet Bhalerao}
\thanks{\raggedright Author names are listed alphabetically by surname.\\ \href{mailto:sgb4@illinois.edu}{sgb4@illinois.edu}, \href{mailto:ludovico.lami@gmail.com}{ludovico.lami@gmail.com}, \href{mailto:leditzky@illinois.edu}{leditzky@illinois.edu}, \href{mailto:wcleung@uwaterloo.ca}{wcleung@uwaterloo.ca},\\ \href{mailto:fmele@caltech.edu}{fmele@caltech.edu}, \href{mailto:graeme.smith@uwaterloo.ca}{graeme.smith@uwaterloo.ca}, \href{mailto:marco.tomamichel@nus.edu.sg}{marco.tomamichel@nus.edu.sg}.}
\affiliation{Department of Mathematics, University of Illinois Urbana-Champaign, Urbana, IL 61801, USA}

\author{Ludovico Lami}
\affiliation{Scuola Normale Superiore, Piazza dei Cavalieri 7, 56126 Pisa, Italy}

\author{Felix Leditzky}
\affiliation{Department of Mathematics, University of Illinois Urbana-Champaign, Urbana, IL 61801, USA}
\affiliation{Illinois Quantum Information Science and Technology (IQUIST) Center, University of Illinois Urbana-Champaign, Urbana, IL 61801, USA}

\author{Debbie Leung}
\affiliation{Department of Combinatorics and Optimization and IQC, University of Waterloo, Waterloo, Ontario, Canada}
\affiliation{Perimeter Institute for Theoretical Physics, Waterloo, Ontario, Canada}

\author{Francesco~Anna~Mele}
\affiliation{Institute for Quantum Information and Matter, Caltech, Pasadena, CA 91125, USA}

\author{Graeme Smith}
\affiliation{Department of Applied Mathematics and IQC, University of Waterloo, Waterloo, Ontario, Canada}

\author{Marco Tomamichel}
\affiliation{Department of Electrical and Computer Engineering, National University of Singapore, Singapore}
\affiliation{Centre for Quantum Technologies, National University of Singapore, Singapore}

\begin{abstract}
The calculation of the quantum capacity of arbitrary quantum channels is a notoriously intractable problem, as it involves evaluating the coherent information over an unbounded number of channel uses. We prove that such a regularisation is unnecessary in the low-noise regime\,---\,that is, when the same single-letter coherent information is sufficiently close to $\log d$, where $d$ is the input dimension and the allowed difference depends only on $d$. In this case the quantum channel capacity is exactly given by the single-letter coherent information. For the paradigmatic case of the qubit depolarising channel, this single-letter collapse happens whenever the total Pauli error probability is at most $0.0444$. In contrast, near the zero-capacity threshold of the depolarising channel, we prove the opposite behaviour: for every finite $N$, there are channels with positive quantum capacity whose coherent information vanishes on up to $N$ uses. For every finite $N$ and all sufficiently small positive noise levels, the private capacity of the depolarising channel strictly exceeds the optimised private information per use for every block of length at most $N$.
\end{abstract}

\maketitle

\noindent\textbf{AI disclaimer.} The first proofs of the results presented in this article were found with the assistance of Astra 6.3. We subsequently simplified them substantially and strove to improve the presentation.  

\compactcontents

\section{Introduction}

\subsection{Our contribution in a nutshell}

The quantum capacity is the fundamental limit governing the transmission of quantum information over a quantum channel. It can be defined as the largest rate (in qubits per channel use) at which we can transmit quantum information reliably, that is, with an error tending to zero as we transmit large blocks of quantum data over many independent uses of the channel. To compute it, we must first calculate an entropic quantity called coherent information. This measures the maximal achievable quantum entropy difference between the receiver of the channel and the environment, which contains the leaked quantum information. A large coherent information signifies that the channel introduces little noise and is therefore very useful for transmitting quantum information, because little of the entanglement the sender intended to share with the receiver has turned into wasteful environment entropy.

The famous Lloyd--Shor--Devetak theorem states that the quantum capacity can be expressed in terms of the coherent information \cite{schumacher1996entanglement,schumacher1996quantum,Lloyd-S-D,barnum1998information,barnum2000capacities,L-Shor-D,L-S-Devetak,kondra2026sharp,cheng2026no,beigi2026strong}. Doing so, however, involves an optimisation over arbitrarily many uses of the channel; the key point here is that entanglement at the input can make that optimisation strictly larger than its one-use counterpart \cite{shor1996syndrome,divincenzo1998capacity}. In fact, evaluating the quantum capacity of a given channel, or even just determining its positivity, may require arbitrarily many uses~\cite{Cubitt2015}, meaning that a general calculation in terms of a single-letter formula is, at least for the time being, out of reach.

And yet, we must not despair: the capacity is \emph{sometimes} easily computable, e.g.\ when the channel is degradable~\cite{Devetak-Shor}, or more generally for informationally degradable channels \cite{cross2017uniform}. When one of these conditions materialises, a miracle happens: \emph{the regularisation is unnecessary}, and the quantum capacity coincides with the one-use coherent information. In particular, it is given by a single-letter\,---\,i.e.\ regularisation-free\,---\,formula, and is therefore computable.
Other classes of channels with known computable quantum capacity are those with zero capacity, including anti-degradable and entanglement-binding channels~\cite{horodecki2000binding} as well as other examples~\cite{zhu2026quantum, hirche2026quantum}.

Unfortunately, both of these sufficient single-letter conditions, degradability and antidegradability, are not met in most applications of interest. To wit, the set of degradable quantum channels has measure zero, meaning that `almost all' channels, in a measure-theoretic sense, are not degradable~\cite[Theorem~3]{Cubitt2008}.
For almost all channels of interest, including those with positive capacity, the regularisation problem thus remains open, and no method is known for calculating the quantum capacity. 
The fundamental question that motivates our work, therefore, is the following:
\begin{center} 
\begin{minipage}{.8\textwidth} \it
For what channels can we obtain a single-letter formula for the quantum capacity?
\end{minipage}
\end{center}
Our answer is surprisingly simple:
\begin{center} 
\begin{minipage}{.8\textwidth} \it
\addtolength{\abovedisplayskip}{-3pt}%
\addtolength{\abovedisplayshortskip}{-3pt}%
For all channels $\NN = \NN_{A\to B}$ with sufficiently low noise, meaning that the one-copy coherent information $I_c(\NN)$ is sufficiently close to the maximum value $\log |A|$, the quantum capacity is exactly given by
\bbb
Q(\NN) = I_c(\NN)\, .
\eee
\end{minipage}
\end{center}
The substantial improvement of our result over the degradability criterion is that it covers a whole neighbourhood of the identity channel on any given quantum system, and in particular a set of channels with non-zero measure. This proves that additivity is a generic phenomenon in the low-noise regime of quantum communication.\footnote{Note that our definition of ``low-noise'' requires the dimension of the output system $B$ to be at least that of the input system $A$, which includes noiseless isometric channels. Any channel $\NN_{A\to B}$ with $|A|>|B|$ is necessarily noisy.} In other words, the additivity violations must be confined to the high-noise region of the space of quantum channels.

Furthermore, we also establish that the opposite behaviour can emerge in the complementary high-noise regime: 
\begin{center}
\begin{minipage}{.8\textwidth} \it
There are fixed systems $A$ and $B$ such that, for quantum channels $A\to B$, an arbitrary number of uses may be needed to even detect that the quantum capacity is positive.
\end{minipage}
\end{center}
This is a significant strengthening of the result of \cite{Cubitt2015} inasmuch as we do not require a growing local dimension to demonstrate this effect, instead employing a one-parameter family of qubit depolarising channels with fixed input and output dimensions.

\subsection{Background}

We now explain the minimal notation that is needed to formulate our main results in rigorous terms. For a state $\rho_A$, we write its von Neumann entropy as
\bb
H(A)_\rho\coloneqq-\Tr[\rho_A\log\rho_A]\, .
\label{von_neumann_entropy_definition}
\ee
The systems in the argument specify the marginal whose entropy we evaluate; for example, $H(AE)_\rho$ is the entropy of $\rho_{AE}$. We use the conditional entropy
\bb
H(A|E)_\rho \coloneqq H(AE)_\rho-H(E)_\rho
\label{conditional_entropy_definition}
\ee
and the mutual information
\bb
I(A:E)_\rho \coloneqq H(A)_\rho + H(E)_\rho - H(AE)_\rho = H(A)_\rho - H(A|E)_\rho\, .
\ee
For a review of these quantities and their properties, see Rubboli et al.~\cite[Sec.~III]{RubboliEtAl2026}.

For a channel $\NN\colon A\to B$ with Stinespring isometry $V\colon A\to B\otimes E$ and complementary channel $\E$, let $\rho_{BE}\coloneqq V\rho_AV^\dagger$, so that $\rho_B=\NN(\rho_A)$ and $\rho_E=\E(\rho_A)$. The coherent information of this input is $\ic(\rho_A,\NN)\coloneqq H(B)_\rho-H(E)_\rho$. We define
\bb
\ic(\NN)\coloneqq\max_{\rho_A\in\mathcal{S}(A)}\ic(\rho_A,\NN)\, .
\label{coherent_information_definition}
\ee
The quantity $\ic(\NN)$ is the coherent information of the channel. Here $\mathcal{S}(A)$ denotes the density operators on $A$. For any system $S$, we denote its maximally mixed state by $\pi_S$.
We use logarithms to base two, with $0\log0\coloneqq0$. The quantum capacity theorem~\cite{schumacher1996entanglement,schumacher1996quantum,Lloyd-S-D,barnum1998information,barnum2000capacities,L-Shor-D,L-S-Devetak} states that
\bb
Q(\NN)=\sup_{n\ge1}\frac1n\ic(\NN^{\otimes n})\, .
\label{eq_LSD}
\ee
The optimisation in $\ic(\NN^{\otimes n})$ allows every state on $A^{\otimes n}$, including states entangled among the $n$ inputs. We prove conditions under which $\ic(\NN^{\otimes n})=n\ic(\NN)$ for every $n$, so that~\eqref{eq_LSD} reduces to $Q(\NN)=\ic(\NN)$. We will see in Section~\ref{sec_jointproof} that even in this case the capacity can be strictly superadditive in combination with a different channel.

A particularly simple example is the qubit depolarising channel $\D_p$, which applies each of the three nonidentity Pauli operators with probability $p/3$ and otherwise leaves the input unchanged. The coherent information of the maximally mixed input is 
\begin{align} 
I_c(\pi_A,\D_p)=1-h_2(p)-p\log3,
\label{eq:hashing-rate}
\end{align} 
where $
h_2(p)\coloneqq-p\log p-(1-p)\log(1-p)$ is the binary entropy.
This rate, called the hashing bound, can be achieved by the random hashing protocol~\cite{Bennett-error-correction}, which accounts for the typical Pauli error pattern, but a quantum code need not distinguish every error: different errors can act identically on the code space. By exploiting this degeneracy, DiVincenzo, Shor and Smolin~\cite{divincenzo1998capacity} obtained rates above the hashing bound at high noise. Subsequent work~\cite{smith2007degenerate,fern2008lower,bausch2021error,agarwal2026enhanced,ahmed2026depolarizing,Yu2026Depol,Goel2026Depol} has pushed the lower bound on the noise threshold for positive quantum capacity to $p\approx 0.2214$.
At low noise, Leditzky, Leung and Smith~\cite[Theorem~14]{leditzky2018low} bounded the possible improvement over the hashing bound \eqref{eq:hashing-rate} by $O(p^2\log(1/p))$ based on the notion of approximate degradability \cite{sutter2017approximate}. Our main result shows that the improvement is exactly zero on a non-trivial interval within the low-noise regime.

We state the three theorems in Section~\ref{main_results} and sketch their proofs in the same order in Section~\ref{proof_sketch}. In Section~\ref{sec_setup} we prove the low-noise formula for the qubit depolarising channel. We develop the tensorisation and smoothing arguments there, then use them in Section~\ref{sec_general} to treat channels without Pauli symmetry. Section~\ref{hn_high_noise_proof} gives the separate argument near the zero-capacity threshold. In Section~\ref{sec_private} we show why private communication can require long blocks even at low noise. Finally, in Section~\ref{sec_jointproof} we pair the depolarising channel with a fixed amplitude damping channel and prove strict superadditivity. We give the additional estimates for asymmetric Pauli noise in Appendix~\ref{app_weights}.

\section{Main results}\label{main_results}

\subsection{Low-noise regime: a single-letter formula for the quantum capacity}

Our first result gives an explicit interval for the qubit depolarising channel. We use the total probability of a nonidentity Pauli error as the noise parameter.
\begin{mainresult}
\begin{thm}[(Single-letter formula for the quantum capacity of a low-noise depolarising channel)]\label{th_dep}
Let $\D_p$ be the qubit depolarising channel
\bb
\D_p(\rho_A)\coloneqq(1-p)\rho_A+\frac p3(X\rho_A X+Y\rho_A Y+Z\rho_A Z)\, .
\label{depolarising_channel_definition}
\ee
For $0\le p\le111/2500=0.0444$, its unassisted quantum capacity is
\bb
Q(\D_p)=\frac1n\ic(\D_p^{\otimes n})= \ic(\D_p)=1-h_2(p)-p\log3\qquad(n\ge1)\, .
\label{depolarising_capacity_formula}
\ee
At every block length $n\ge1$, the maximally mixed input attains this value of the coherent information per channel use.
\end{thm}
\end{mainresult}

In the convention $\rho_A\mapsto(1-\lambda)\rho_A+\lambda \mathds{1}/2$, the interval is $0\le\lambda\le0.0592$, since $\lambda=4p/3$. 
Note that the $p$-interval $[0,0.0444]$ in Theorem~\ref{th_dep} is \emph{contained} in the region of depolarising channels with single-letter quantum capacity formula. 
We do not claim that $0.0444$ is a transition point in this behavior, and we merely verify it with rational inequalities.

The same approach applies without Pauli symmetry. In the next theorem the output dimension may be any finite number: the allowed difference $\log d-\ic(\NN)$ depends only on the input dimension.
\begin{mainresult}
\begin{thm}[(Single-letter formula for the quantum capacity of general low-noise channels)]\label{th_general}
For every channel $\NN$ with input dimension $d\ge2$ and finite output dimension,
\bb
\ic(\NN)\ge\log d-\frac{1}{12d^2}\qquad\Longrightarrow\qquad Q(\NN)=\ic(\NN)\, .
\label{near_maximal_condition}
\ee
\end{thm}
\end{mainresult}

As $\ic(\NN)\le\log |B|$ and $\log d-\log(d-1)>1/(12d^2)$, the hypothesis already implies $|B|\ge d$. For fixed input and output spaces, this condition holds throughout a neighbourhood of every isometric channel, by continuity of entropy~\cite{Audenaert2007}. We prove exact additivity at every block length in Section~\ref{sec_general}.

\subsection{High-noise regime: arbitrarily many uses are needed}
\label{hn_high_noise_main}

The low-noise theorem identifies the capacity from one use of the channel. Near the zero-capacity threshold, the behaviour is very different: however many block lengths we examine, all of their optimised coherent informations can vanish while the capacity is positive. Cubitt et al.~\cite{Cubitt2015} established such a phenomenon for channels whose dimensions grow in the blocklength.
In contrast, we demonstrate the same phenomenon for the qubit depolarising channel, that is, where both the input and output are qubits, instead varying the depolarising probability given the prescribed block length.

First, we define the \emph{threshold} of the 1-parameter family $\D_p$ as
\bb
p_*\coloneqq\sup\bigl\{p\in[0,1]:Q(\mathcal{D}_p)>0\bigr\}\, .
\label{depolarising_threshold}
\ee
Ahmed et al.~\cite[pp.~4--5]{ahmed2026depolarizing} reported positive quantum capacity at $p\approx 0.2029$. Using their Gaussian limit, Yu~\cite[Theorem~1]{Yu2026Depol} obtained $p_*\ge 3(1-1/\sqrt{2})/4\approx 0.21967$. More recently, Goel~\cite[Secs.~6.5--6.6]{Goel2026Depol} reported $Q(\D_p)>0$ at $p=0.22139222$. The no-cloning bound gives $p_*\le 1/4$.
Our next main result shows that an unbounded number of channel copies is needed to certify positive quantum capacity of depolarising channels near the threshold $p_*$.

\begin{mainresult}
\begin{thm}[(Unbounded block lengths)]\label{hn_th_main}
Let $\mathcal{D}_p(\rho_A)=(1-p)\rho_A+\frac p3(X\rho_A X+Y\rho_A Y+Z\rho_A Z)$ be the qubit depolarising channel.
For every positive integer $N$ there exists $p_N<p_*$ such that, for every $p$ satisfying $p_N\le p<p_*$, we have
\bb
\ic\big(\mathcal{D}_p^{\otimes k}\big)=0 \quad \text{for $1\le k\le N$, but}\quad Q(\mathcal{D}_p)>0\, .
\ee
\end{thm}
\end{mainresult}

Thus no fixed truncation of the coherent-information regularisation detects every positive capacity within this one-parameter family. The theorem concerns detection by optimised coherent information; it does not by itself establish that the capacity is uncomputable from the channel parameter to prescribed additive error. For each $N$ we vary only $p$. Any channel in the stated interval has positive coherent information at some larger block length, by~\eqref{eq_LSD}. We give the complete argument in Section~\ref{hn_high_noise_proof}.

\subsection{Private capacity at low noise}

The private capacity $P(\NN)$ is the largest rate at which we can send classical messages reliably while keeping them secret from the environment. For an ensemble $\{\lambda_j,\rho_j\}$ with average $\bar\rho$, we can express the difference between the receiver's and the environment's Holevo informations as
\bb
 I(X:B)-I(X:E)=\ic(\bar\rho,\NN)-\sum_j\lambda_j\ic(\rho_j,\NN)\, ,
 \label{eq_private}
\ee
where the classical register $X$ records the index $j$. We write $P^{(1)}(\NN)$ for the maximum of~\eqref{eq_private} over all such ensembles. By the private coding theorem~\cite{CWY,L-S-Devetak},
\bb
 P(\NN)=\lim_{n\to\infty}\frac1n P^{(1)}\big(\NN^{\otimes n}\big)\, .
 \label{private_capacity_formula}
\ee
Can we dispense with this regularisation under the same low-noise assumption as in Theorem~\ref{th_dep}?

\begin{mainresult}
\begin{prop}[(Unbounded block lengths for the private capacity)]\label{prop_private_blocks}
For every positive integer $N$ and all sufficiently small $p>0$, the qubit depolarising channel $\D_p$ satisfies
\bb
Q(\D_p)=\ic(\D_p)\qquad\text{but}\qquad P(\D_p)>\frac1k\,P^{(1)}\big(\D_p^{\otimes k}\big)\quad(1\le k\le N)\, .
\label{pb_eq_claim}
\ee
\end{prop}
\end{mainresult}

The range of $p$ depends on $N$. In fact, as $p\to0^+$, the best private information per use available with at most $N$ copies captures a vanishing fraction of the difference $P(\D_p)-Q(\D_p)$, as we show in~\eqref{pb_eq_fraction}.

\subsection{Strict superadditivity arbitrarily close to the identity}

Theorem~\ref{th_dep} tells us what happens when we use the same channel repeatedly. What if we use a second channel alongside it? We can take the very same second channel for every positive $p$ in the low-noise interval.

\begin{mainresult}
\begin{prop}[(Strict superadditivity with a fixed partner)]\label{th_joint}
The qubit amplitude damping channel $\A_{1/2}$ with damping probability $1/2$ has zero quantum capacity. For every $0<p\le0.0444$,
\bb
 \ic(\D_p\otimes\A_{1/2})>Q(\D_p)+Q(\A_{1/2})=1-h_2(p)-p\log 3\, .
 \label{fixed_partner_gain}
\ee
A separable input of rank two suffices to witness the strict inequality.
\end{prop}
\end{mainresult}

Thus even a single use of the pair beats the sum of the two regularised capacities. In Section~\ref{sec_jointproof} we prove the result for all damping probabilities $1/2\le\gamma<1$ and give its extension to asymmetric Pauli noise.

\section{Sketch of the arguments} \label{proof_sketch}

In both low-noise proofs we compare an arbitrary input $\rho_{A^n}$ on $n$ uses with $n$ copies of a full-rank state $\tau_A$. Write $\rho_{B^n}$ and $\rho_{E^n}$ for the two outputs of $\rho_{A^n}$. When the coherent information is stationary at $\tau_A$, we have
\bb
n\ic(\tau_A,\NN)-\ic(\rho_{A^n},\NN^{\otimes n})
=\rel{D}{\rho_{B^n}}{\NN(\tau_A)^{\otimes n}}-\rel{D}{\rho_{E^n}}{\E(\tau_A)^{\otimes n}}\, , 
\label{sketch_general_target}
\ee
where $\E$ is a complementary channel for $\NN$.
Thus the product input is optimal if we can upper-bound the second relative entropy by the first for every $n$. We start with the depolarising channel, where $\tau_A=\pi_A$ and we can compute the relevant quadratic expression in the Pauli basis. For a general channel we use the small difference $\log d-\ic(\NN)$ to obtain a corresponding bound. Near the zero-capacity threshold we ask a different question: can the capacity be positive at the first noise parameter where the optimised coherent information of a given block vanishes?

\subsection{The depolarising channel at low noise}

For the qubit depolarising channel, $\tau_A=\pi_A$.
We use the isometry that records the Pauli error in an orthonormal basis of $E$. For $q=(1-p,p/3,p/3,p/3)$, the two reference outputs in~\eqref{sketch_general_target} are $\D_p(\pi_A)=\pi_B$ and $\E(\pi_A)=\gamma_q=\diag(q)$. To compare their relative entropies we first pass to a quadratic expression, for which we can compute the effect of each Pauli error explicitly.

\head{The one-qubit comparison}
For a Pauli operator $P$, let $|P|$ be the number of nonidentity tensor factors.  For a Hermitian operator $T$ on $m$ qubits, we group its Pauli coefficients according to $|P|$. For $c\ge0$, put
\bb
F_c(T)\coloneqq\sum_{P\in\{\mathds{1},X,Y,Z\}^{\otimes m}}c^{|P|} \; \big|\Tr[PT]\big|^2\, ,
\label{pauli_quadratic_definition}
\ee
with weight one for the identity string. 
Consider $\widetilde Q_2(X\|\sigma)\coloneqq\big\|\sigma^{-1/4}X\sigma^{-1/4}\big\|_2^2$.   
Taking inverse powers on the support of $\gamma_q$, we find
\bb
\rel{\widetilde Q_2}{\E^{\otimes m}(T)}{\gamma_q^{\otimes m}}=F_{a_p}(T)\, ,\qquad
a_p=2\sqrt{p(1-p)/3}+2p/3\, .
\label{sketch_pauli_calculation}
\ee
The weights factor because the errors on different qubits are independent. The coefficient $\Tr[PT]$ still involves the whole input. At one use, the comparison we need is
\bb
F_{a_p}(V^\dagger\omega_{BE}V)\le F_{1/3}(\omega_B)\qquad\forall\ \omega_{BE}\ge0\, ,
\label{sketch_pauli_one_site}
\ee
where $V$ is a Stinespring isometry for $\D_p$ and $\omega_B=\Tr_E[\omega_{BE}]$. We prove this for $p\le0.0444$ by testing the receiver along the Bloch vector of $V^\dagger\omega_{BE}V$. By a Schur complement we can bound that expectation using the compression alone (Lemmas~\ref{schur_compression_lemma} and~\ref{lem_dep}).

\head{Key tensorisation mechanism}
Why should an inequality on one qubit hold on $n$ qubits when the input can be entangled? Piani's compatibility condition gives the underlying idea~\cite{Piani2009} (see Theorem~1 there, and especially its proof). A concrete illustration is the multiplicativity lemma of Harrow and Montanaro~\cite[Lemma~10]{HM}. Write $\sep(A:B)$ for the states separable across $A:B$. Their support function is
\bb
h_{\sep(A:B)}(K)\coloneqq\max_{\sigma\in\sep(A:B)}\Tr[K\sigma]\, .
\label{separable_support_function}
\ee
If $0\le K\le\mathds{1}_{AB}$ is separable across $A:B$, then for every $n\ge1$,
\bb
h_{\sep(A^n:B^n)}(K^{\otimes n})=h_{\sep(A:B)}(K)^n\, .
\label{sketch_separable_multiplicativity}
\ee
Indeed, in a state separable across $A_1A_2:B_1B_2$, Alice's two systems $A_1A_2$ may be entangled, as may Bob's $B_1B_2$. If we test $A_2B_2$ with $K$ and trace out that pair, the conditional operator on $A_1B_1$ is still separable across $A_1:B_1$, as each product term of $K$ amounts to one local test for Alice and one for Bob. This is the compatibility that allows us to use the same one-copy bound on every remaining pair.

For our comparison the two systems are replicas of $BE$. When $0\le c\le1/3$, we can write $F_c(T)$ as a sum of squares $\big(\Tr[MT]\big)^2$ with $M\ge0$. Each square corresponds to the test $M\otimes M$ on the two replicas. If we condition both replicas on the same test on one qubit, the remaining operators are again identical and positive. Thus we can apply~\eqref{sketch_pauli_one_site} successively, even for a correlated input. We give the precise statement in Lemma~\ref{lem_tensor} for the cone of sums of $Q_i\otimes Q_i$ with $Q_i\ge0$.

For a positive joint operator $\omega_{B^mE^m}$ of trace at most one, put $\nu_{A^m}=(V^{\otimes m})^\dagger\omega_{B^mE^m}V^{\otimes m}$. By tensorisation and $F_{1/3}(\omega_{B^m})\le F_1(\omega_{B^m})=2^m\Tr[\omega_{B^m}^2]$, we obtain
\bb
\rel{\widetilde Q_2}{\E^{\otimes m}(\nu_{A^m})}{\gamma_q^{\otimes m}}
\le 2^m\|\omega_{B^m}\|_\infty\, .
\label{sketch_quadratic_comparison}
\ee
We now use the smooth min-entropy AEP~\cite{TCR09,KHATRI}. For $m$ independent repetitions of a fixed $n$-qubit input, we choose a smoothed receiver marginal satisfying
\bb
\frac1m\log\big(2^{nm}\|\omega_{B^{nm}}\|_\infty\big)
\le n-H(B^n)_\rho+o_n(1)\qquad(m\to\infty)\, .
\label{sketch_pauli_aep}
\ee
By Uhlmann's theorem we extend this marginal to a joint state close to the actual output. After compressing back to the input space and normalising, we may have introduced correlations among the $m$ blocks. Each block, however, is still close to the original $n$-qubit input. By subadditivity we can bound the entropy of the full environment from above by the sum of the entropies of these blocks. Thus we only need continuity on a fixed number $n$ of systems when we take the limit in~\eqref{sketch_quadratic_comparison}. In Lemma~\ref{lem_filter} we obtain
\bb
 \rel{D}{\rho_{E^n}}{\gamma_q^{\otimes n}}\le\rel{D}{\rho_{B^n}}{\pi_B^{\otimes n}}\, .
 \label{sketch_pauli_relative_entropy}
\ee
By~\eqref{sketch_general_target}, the maximally mixed input $\pi_A^{\otimes n}$ therefore attains the maximum $n[1-H(q)]$ for every $n$.

\subsection{Channels with nearly maximal coherent information}

Let $\psi_{RA}$ purify a one-copy maximiser $\tau_A$ for a channel $\NN$, and let $\varphi_{RBE}$ be its image under a Stinespring isometry $V\colon A\to B\otimes E$ of $\NN$. By purity,
\bb
\log d-\ic(\NN)=D(\tau_A\|\pi_A)+I(R:E)_\varphi\, .
\label{sketch_deficit_decomposition}
\ee
Under the hypothesis of Theorem~\ref{th_general}, the first term is small enough to ensure that $\tau_A$ has full rank. By stationarity at the maximiser we then obtain~\eqref{sketch_general_target}. Moreover, $I(R:E)_\varphi=I(R:A)_\psi-I(R:B)_\varphi$. Since this difference is small, by recoverability~\cite[Corollary~4.2]{Sutter2017} we can approximately recover $\psi_{RA}$ from $\varphi_{RB}$ while recovering $\tau_A$ exactly from $\NN(\tau_A)$.

We use $I(R:E)_\varphi$ to bound how much Eve can detect of a traceless perturbation of $\tau_A$. By testing the recovered purification against $\psi_{RA}$, we bound how much of the same perturbation survives recovery. As in the Pauli case, we compare the two at one use and then tensorise to obtain
\bb
\rel{\widetilde Q_2}{\E^{\otimes k}(\nu_{A^k})}{\E(\tau_A)^{\otimes k}}
\le \rel{\widetilde Q_2}{\omega_{B^k}}{\NN(\tau_A)^{\otimes k}}\, ,
\label{sketch_general_quadratic_target}
\ee
where $\nu_{A^k}=(V^{\otimes k})^\dagger\omega_{B^kE^k}V^{\otimes k}$ for any $\omega_{B^kE^k}\ge0$ on the supports of the two reference outputs. At $k=nm$, the AEP now gives a smoothed receiver marginal with
\bb
\frac1m\rel{\widetilde D_2}{\omega_{B^{nm}}}{\NN(\tau_A)^{\otimes nm}}
\le\rel{D}{\rho_{B^n}}{\NN(\tau_A)^{\otimes n}}+o_n(1)\qquad(m\to\infty)\, .
\label{sketch_general_aep}
\ee
Combining the two inequalities gives the required relative entropy comparison.

\subsection{The depolarising channel near the zero-capacity threshold}

For the high-noise result in Theorem~\ref{hn_th_main}, we focus on the region of the depolarising parameter $p$ close to the threshold $p_*$ defined in~\eqref{depolarising_threshold}. For $p<q\le1/4$ the channel $\D_q$ is $\D_p$ followed by additional Pauli noise, so neither the coherent information of any input nor the capacity can increase with the noise parameter; see~\eqref{hn_eq_modulus}. Consequently, it suffices to find, for every positive integer $N$, a single noise parameter $p_N$ with
\bb
 \ic\big(\D_{p_N}^{\otimes N}\big)=0\qquad\text{and}\qquad Q(\D_{p_N})>0\, .
 \label{sketch_unbounded_blocks}
\ee
Indeed, the first property then holds for every $p_N\le p<p_*$ and every block length $k\le N$, while the second forces $p_N<p_*$, and the capacity is positive for every $p<p_*$.

We choose $p_N$ to be the first noise parameter at which the optimised coherent information of $N$ uses vanishes. Maximisers just below $p_N$ have positive coherent information, and a limit $\tau$ of such maximisers attains zero at $p_N$. Could $\tau$ be pure? To exclude this, regard the $N$ uses as one channel $\NN=\D_{p_N}^{\otimes N}$. With positive probability the receiver gets a maximally mixed state, while the environment can retain the input in that branch. For an input with largest eigenvalue $1-t$, this branch gives the environment Holevo information of order $t\log(1/t)$ about the spectral ensemble, while the receiver only obtains information on the order of $t$. Hence mixed inputs that are nearly pure have strictly negative coherent information, and $\tau$ is mixed. 

In Section~\ref{hn_sec_first_zero} we use $\tau$ in two ways.
First, we split $\tau$ into a nearly pure state and a remainder. This gives a binary ensemble with positive private information $\Delta=I(X:B)-I(X:E)$. To convert the private signal into coherent information, we purify the two ensemble members with a register $F$. If a half-erasure channel transmits $F$, the receiver gets the purifying register. If it erases $F$, the environment gets it. Averaging the coherent information over the two equally likely flags gives half the private information~\cite{superactivation}. We need to transmit using $\D_{p_N}$ alone.

Second, the coherent information of $\tau$ has zero mean but positive variance. By second-order coding~\cite{BeigiDattaLeditzky2016}, sufficiently many uses of $\NN$ can therefore transmit a register of any fixed dimension with entanglement fidelity close to one half. We send the purifying registers of $n$ copies of the ensemble through a single such code. Unlike the half-erasure channel, the code does not tell the receiver whether transmission succeeded. This missing flag costs at most one bit for the entire block, while the gain is of order $n\Delta$. For sufficiently large $n$ the coherent information is therefore positive.

\section{Proof of additivity for low-noise depolarising channels}\label{sec_setup}

We first express the coherent-information comparison in terms of the two output relative entropies. We then prove a transfer lemma that we will also use for Theorem~\ref{th_general}, and reduce the required quadratic comparison to one qubit by the key tensorisation mechanism.

\subsection{Coherent information in terms of the two outputs}

Let $q=(1-p,p/3,p/3,p/3)$. We use the Pauli operators
\bb
P_0=\mathds{1},\qquad P_1=X,\qquad P_2=Y,\qquad P_3=Z
\label{pauli_operators}
\ee
and write the depolarising channel and a Stinespring isometry as
\bb
\D_p(\rho_A)\coloneqq\sum_iq_iP_i\rho_AP_i,\qquad
V|v\rangle_A\coloneqq\sum_i\sqrt{q_i}\,P_i|v\rangle_B|i\rangle_E\, .
\label{pauli_dilation}
\ee
The complementary channel is
\bb
\E(\rho_A)\coloneqq\Tr_B[V\rho_AV^\dagger]\, .
\label{pauli_complement}
\ee
The receiver marginal is $\D_p(\rho_A)=\Tr_E[V\rho_AV^\dagger]$. We fix an arbitrary state $\rho_{A^n}$ on $A^{\otimes n}$, allowing entanglement among these systems, and define
\bb
\rho_{B^n}\coloneqq\D_p^{\otimes n}(\rho_{A^n}),\qquad
\rho_{E^n}\coloneqq\E^{\otimes n}(\rho_{A^n})\, .
\label{pauli_output_states}
\ee
For the quadratic comparison we restrict the environment to labels with $q_i>0$, write $H(q)=-\sum_iq_i\log q_i$, and use the reference state
\bb
\gamma_q\coloneqq\diag(q)\, .
\label{pauli_environment_reference}
\ee
Thus $\gamma_q$ is positive definite on the environment space in use. By Pauli orthogonality, we obtain
\bb
\D_p(\pi_A)=\pi_B,\qquad \E(\pi_A)=\gamma_q,\qquad
\ic(\pi_{A^n},\D_p^{\otimes n})=n[1-H(q)]\, .
\label{pauli_product_coherent_information}
\ee
For states $\rho,\sigma$ on the same finite-dimensional system, the Umegaki relative entropy~\cite[Definition~1, Eq.~(4.1)]{Umegaki1962} is
\bb
D(\rho\|\sigma)\coloneqq\begin{cases}
\Tr[\rho(\log\rho-\log\sigma)],&\supp\rho\subseteq\supp\sigma,\\
+\infty,&\text{otherwise}.
\end{cases}
\label{umegaki_relative_entropy}
\ee
For the outputs in~\eqref{pauli_output_states}, we have
\bb
D(\rho_{B^n}\|\pi_{B^n})&=n-H(B^n)_\rho,\\
\rel{D}{\rho_{E^n}}{\gamma_q^{\otimes n}}&=nH(q)-H(E^n)_\rho\, .
\label{eq_loss}
\ee
We obtain the first identity from $\pi_{B^n}=\mathds{1}/2^n$. For the second, we use that the diagonal of $\rho_{E^n}$ is $q^{\otimes n}$ because each Pauli error is unitary. By subtracting, we obtain~\eqref{sketch_general_target} with $\tau_A=\pi_A$. By Lemma~\ref{lem_filter} below, it therefore remains to establish~\eqref{eq_core} with reference outputs $\pi_B$ and $\gamma_q$.

\subsection{From a quadratic comparison to relative entropy}

For a Hermitian operator $X$ and a positive definite state $\sigma$ on the same finite-dimensional system, put
\bb
\widetilde Q_2(X\|\sigma)\coloneqq\big\|\sigma^{-1/4}X\sigma^{-1/4}\big\|_2^2\, ,
\label{quadratic_renyi_definition}
\ee
where $\|Y\|_2^2=\Tr[Y^\dagger Y]$. For a state $\rho$, its logarithm is the sandwiched R\'enyi divergence of order two~\cite{muellerlennert2013renyi,wilde2014strong} (see also~\cite[Eq.~(155)]{RubboliEtAl2026}). For singular $\sigma$ we take inverse powers on its support when $X$ is supported there. By monotonicity in the R\'enyi order and the limit at order one~\cite[Propositions~7.31--7.32]{KHATRI},
\bb
D(\rho\|\sigma)\le\widetilde D_2(\rho\|\sigma)=\log\widetilde Q_2(\rho\|\sigma)\, .
\label{eq_renyi}
\ee
For normalised states $\rho,\sigma$, the purified distance is given by~\cite[Eq.~(2)]{RubboliEtAl2026}
\bb
P(\rho,\sigma)\coloneqq\sqrt{1-\big\|\sqrt\rho\sqrt\sigma\big\|_1^2}\, .
\label{purified_distance_definition}
\ee
Smoothing the receiver output may take it outside the range of the channel. We therefore compare quadratic expressions on all positive joint operators.

\begin{lemma}[(Transfer to relative entropy)]\label{lem_filter}
Let $V\colon A\to B\otimes E$ be a Stinespring isometry for a finite-dimensional channel $\NN$, with complementary channel $\E$, and let $\tau_A$ be a full-rank state. Write $\sigma_B=\NN(\tau_A)$ and $\sigma_E=\E(\tau_A)$, restricting each output space to the support of its reference state. Suppose that for every $k\ge1$ and every positive $\omega_{B^kE^k}$ with marginal $\omega_{B^k}$,
\bb
\Rel{\widetilde Q_2}{\E^{\otimes k}\big((V^{\otimes k})^\dagger\omega_{B^kE^k}V^{\otimes k}\big)}{\sigma_E^{\otimes k}}
\le\rel{\widetilde Q_2}{\omega_{B^k}}{\sigma_B^{\otimes k}}\, .
\label{eq_core}
\ee
Then, for every $n\ge1$ and input state $\rho_{A^n}$, the outputs $\rho_{B^n}=\NN^{\otimes n}(\rho_{A^n})$ and $\rho_{E^n}=\E^{\otimes n}(\rho_{A^n})$ satisfy
\bb
\rel{D}{\rho_{E^n}}{\sigma_E^{\otimes n}}\le\rel{D}{\rho_{B^n}}{\sigma_B^{\otimes n}}\, .
\label{eq_transfer}
\ee
When $B$ is a qubit and $\sigma_B=\pi_B$, it also suffices to assume~\eqref{eq_core} for normalised joint states with the right-hand side replaced by $2^k\|\omega_{B^k}\|_\infty$, as in~\eqref{sketch_quadratic_comparison}.
\end{lemma}
\begin{proof}
Fix $n,\rho_{A^n}$ and repeat this block $m$ times, putting $k=nm$. For each $\delta>0$ and all sufficiently large $m$, there is a normalised state $\omega_{B^k}$ at purified distance at most $1/m$ from $(\rho_{B^n})^{\otimes m}$ such that
\bb
\frac1m\rel{\widetilde D_2}{\omega_{B^k}}{\sigma_B^{\otimes k}}
\le\rel{D}{\rho_{B^n}}{\sigma_B^{\otimes n}}+\delta\, .
\label{general_receiver_aep}
\ee
To see this, we use $\widetilde D_2\le D_{\max}$ and smooth the max relative entropy over normalised states. More precisely, we use the following definitions (see~\cite[Eq.~(150) and the discussion following Eq.~(258)]{RubboliEtAl2026})
\bb
 D_{\max}(\rho\|\sigma)&\coloneqq\log\inf\{\lambda:\rho\le\lambda\sigma\}\, ,\\
 D_{\max}^{\epsilon}(\rho\|\sigma)&\coloneqq\min_{\substack{\rho'\text{ a state}\\P(\rho',\rho)\le\epsilon}}D_{\max}(\rho'\|\sigma)\, .
 \label{max_relative_entropies}
\ee
For fixed $\alpha>1$, by the smooth max relative entropy bound and additivity~\cite[Propositions~7.32 and~7.65, Eq.~(7.8.47)]{KHATRI}, we have
\bb
\Rel{D_{\max}^{1/m}}{(\rho_{B^n})^{\otimes m}}{\sigma_B^{\otimes k}}\le m\rel{\widetilde D_\alpha}{\rho_{B^n}}{\sigma_B^{\otimes n}}+O_\alpha(\log m)\, .
\label{general_smooth_max_bound}
\ee
By choosing $\alpha$ sufficiently close to one using the order-one limit~\cite[Proposition~7.31]{KHATRI}, and then taking $m$ sufficiently large, we obtain~\eqref{general_receiver_aep}.

By Uhlmann's theorem~\cite[Theorem~6.8]{KHATRI}, we can extend $\omega_{B^k}$ to a normalised state $\omega_{B^kE^k}$ within the same purified distance of $V^{\otimes k}(\rho_{A^n})^{\otimes m}(V^{\otimes k})^\dagger$. To do so, we purify the latter state, enlarging the auxiliary register if necessary, apply the theorem across the receiver and all remaining systems, and then trace out the auxiliary register. This extension has precisely the receiver marginal already chosen. Put $\nu=(V^{\otimes k})^\dagger\omega_{B^kE^k}V^{\otimes k}$ and $t=\Tr[\nu]$. Since compression contracts the trace norm and purified distance bounds trace distance, we obtain
\bb
\big\|\nu-(\rho_{A^n})^{\otimes m}\big\|_1\le2/m,\qquad 1-2/m\le t\le1\, .
\label{filter_compression_error}
\ee
Thus $\eta\coloneqq\E^{\otimes k}(\nu/t)$ satisfies $\big\|\eta-(\rho_{E^n})^{\otimes m}\big\|_1\le4/m$ for $m>2$. By~\eqref{eq_renyi}, quadratic homogeneity, \eqref{eq_core} and~\eqref{general_receiver_aep}, we obtain
\bb
\frac1m\rel{D}{\eta}{\sigma_E^{\otimes k}}
&\le\frac1m\rel{\widetilde D_2}{\omega_{B^k}}{\sigma_B^{\otimes k}}-\frac2m\log t\\
&\le\rel{D}{\rho_{B^n}}{\sigma_B^{\otimes n}}+\delta-\frac2m\log t\, .
\label{filtered_entropy_estimate}
\ee
For a lower bound on the left-hand side we only need continuity on a fixed block of $n$ outputs. Write $\eta_j$ for the marginal on the $j$th block. By subadditivity of entropy and the product form of the reference, we obtain
\bb
\frac1m\rel{D}{\eta}{\sigma_E^{\otimes k}}
&\ge\frac1m\sum_{j=1}^m\rel{D}{\eta_j}{\sigma_E^{\otimes n}}\\
&=\rel{D}{\rho_{E^n}}{\sigma_E^{\otimes n}}+o(1)\qquad(m\to\infty)\, .
\label{general_transfer_entropy_limit}
\ee
Here $\|\eta_j-\rho_{E^n}\|_1\le4/m$ uniformly in $j$, and relative entropy with fixed full-rank reference is continuous on this fixed block, by entropy continuity~\cite{Audenaert2007} and continuity of the log-reference term. By taking $m\to\infty$ and then $\delta\to0^+$, we obtain~\eqref{eq_transfer}.

For the qubit version, the same smoothing argument gives~\eqref{general_receiver_aep} with $D_{\max}$ in place of $\widetilde D_2$. Since $D_{\max}(\omega_{B^k}\|\pi_B^{\otimes k})=\log(2^k\|\omega_{B^k}\|_\infty)$, by the weaker hypothesis we obtain the same bound on $m^{-1}D(\eta\|\sigma_E^{\otimes k})$.
\end{proof}

\subsection{Key tensorisation mechanism}

A quadratic form $\sum_i(\Tr[M_iT])^2$ with $M_i\ge0$ is the expectation of $\sum_iM_i\otimes M_i$ on $T\otimes T$. When we condition both replicas on the same positive test, the remaining operators are again identical and positive. We use this property to apply a one-copy inequality repeatedly, following the conditioning principle of Piani~\cite[Theorem~1]{Piani2009} and the related multiplicativity argument of Harrow and Montanaro~\cite[Lemma~10]{HM}. We retain both the ordinary separable cone and the cone of identical positive products in the following statement.

\begin{lemma}[(Key tensorisation mechanism)]\label{lem_tensor}
Let $A,B$ be finite-dimensional systems. Write $\sep(A:B)$ for the separable states. When $A$ and $B$ are identified copies of the same system, write $\sep'(A:B)$ for the convex hull of $\rho\otimes\rho$ over all states $\rho$. Choose either
\bb
\mathcal{C}=\cone\big(\sep(A:B)\big)
\qquad\text{or}\qquad
\mathcal{C}=\cone\big(\sep'(A:B)\big)\, ,
\label{tensorisation_cone}
\ee
where $\cone(\mathcal{X})$ denotes the cone generated by a set $\mathcal{X}$. For each positive integer $m$, let $\mathcal{C}_m$ denote the corresponding cone on $A^m:B^m$; in particular, $\mathcal{C}_1=\mathcal{C}$. The states within each of the two systems $A^m$ and $B^m$ may be entangled among the $m$ copies. Let $K,L\in\mathcal{C}$ satisfy
\bb
\Tr[K\sigma]\le\Tr[L\sigma]\qquad\forall\ \sigma\in\mathcal{C}\, .
\label{positive_test_assumption}
\ee
Then, for every positive integer $m$,
\bb
\Tr\big[K^{\otimes m}\sigma\big]\le\Tr\big[L^{\otimes m}\sigma\big]
\qquad\forall\ \sigma\in\mathcal{C}_m\, .
\label{positive_test_tensor_product}
\ee
The tensor factors of $K^{\otimes m}$ and $L^{\otimes m}$ are regrouped across $A^m:B^m$. By homogeneity, it suffices to test the hypothesis on trace-one elements of $\mathcal{C}$. The conclusion also holds for different local pairs $K_s,L_s$, possibly on different finite-dimensional systems, provided each pair satisfies the corresponding one-copy hypothesis and the same choice of cone is used at every site.
\end{lemma}
\begin{proof}
For two sites, we write
\bb
L^{\otimes2} - K^{\otimes2} = (L - K) \otimes K + L \otimes (L - K)\, .
\label{tensor_comparison_two_sites}
\ee
First choose $\mathcal{C}=\cone(\sep'(A:B))$ and a generator $\omega_{12} \otimes\omega_{12}$, where $\omega_{12} \ge 0$ may be entangled across sites $1:2$. Expanding $K = \sum_j Q_j \otimes Q_j$ on site 2, we define
\bb
\eta_1^{(j)} \coloneqq \Tr_2\big[(\mathds{1} \otimes Q_j)\omega_{12}\big]\, .
\label{conditional_positive_operator}
\ee
Each $\eta_1^{(j)}$ is positive, since under the partial trace we can replace the product by $(\mathds{1} \otimes\sqrt{Q_j})\omega_{12}(\mathds{1} \otimes\sqrt{Q_j})$. The expectation of the first term in~\eqref{tensor_comparison_two_sites} is therefore
\bb
\sum_j\Tr\big[(L - K)(\eta_1^{(j)} \otimes\eta_1^{(j)})\big] \ge 0\, ,
\label{tensor_comparison_conditioned}
\ee
by~\eqref{positive_test_assumption}. For the second term, we expand $L$ on site 1 and apply the same hypothesis to the two identical conditional operators on site 2. By linearity, we obtain the claim for every element of $\mathcal{C}_2$.

For $m$ sites, we use the telescoping identity
\bb
L^{\otimes m} - K^{\otimes m} = \sum_{s=1}^m L^{\otimes(s-1)} \otimes (L - K) \otimes K^{\otimes(m-s)}\, .
\label{tensor_comparison_telescoping}
\ee
Fixing one product test from each factor off site $s$, we condition the two replicas on identical positive operators. What remains is again a pair of identical positive operators on site $s$, to which~\eqref{positive_test_assumption} applies. Thus every term in~\eqref{tensor_comparison_telescoping} has nonnegative expectation.

For $\mathcal{C}=\cone(\sep(A:B))$, a generator has the form $\rho \otimes\tau$, and a product test has the form $P \otimes Q$. Conditioning leaves a product of two positive operators, which may be different. This is precisely the class tested by~\eqref{positive_test_assumption} in the separable case, so the same telescoping proof applies. It also applies to different local pairs $K_s,L_s$, with the corresponding hypothesis at each site. Finally, sums of positive tests may be replaced by measurable integrals whenever the resulting operator integrals are finite: we integrate the same pointwise nonnegative expressions. In our later application, the tests depend continuously on a rank-one projector drawn from a compact space, so this condition holds.
\end{proof}

\subsection{A one-qubit comparison suffices}

We use $F_c$ from~\eqref{pauli_quadratic_definition}. Addition of Pauli labels means multiplication modulo phase, and $P_u=P_{u_1}\otimes\cdots\otimes P_{u_m}$ for a string $u$. Put
\bb
 a_p\coloneqq2\sqrt{\frac{p(1-p)}3}+\frac{2p}3\, .
\label{depolarising_pauli_weight}
\ee
The $xy$ entry of $\E(T)$ is $\sqrt{q_xq_y}\Tr[P_yP_xT]$. By conjugating with $\gamma_q^{-1/4}$ on its support, we change the prefactor to $(q_xq_y)^{1/4}$. After squaring the moduli and grouping by $u=x+y$, we find that the weight of $|\Tr[P_uT]|^2$ is
\bb
\sum_x\sqrt{q_xq_{x+u}}=\begin{cases}1,&u=0,\\a_p,&u\ne0.\end{cases}
\label{depolarising_one_use_expansion}
\ee
At $m$ uses these weights multiply, so a Pauli string $P$ has weight $a_p^{|P|}$. We have therefore proved~\eqref{sketch_pauli_calculation} for every Hermitian input, including inputs with correlations among the qubits.

For a single qubit and $0\le c\le1/3$, let $P_{i,\pm}=(\mathds{1}\pm P_i)/2$. By summing over the two signs to cancel the cross terms, we obtain
\bb
F_c(T)=(1-3c)(\Tr[T])^2+2c\sum_{i=1}^3\sum_\pm\big(\Tr[P_{i,\pm}T]\big)^2\, .
\label{depolarising_positive_tests}
\ee
Products of these positive tests give~\eqref{pauli_quadratic_definition}. For a test $M$ on the compression $V^\dagger\omega_{BE}V$, the corresponding joint test is $VMV^\dagger$; for a test on $\omega_B$, it is $M\otimes\mathds{1}_E$. The sums of identical products of these tests therefore lie in the cone generated by $\sep'$ on the two replicas of $BE$. Once we prove $a_p\le1/3$ and the one-qubit comparison~\eqref{sketch_pauli_one_site}, by Lemma~\ref{lem_tensor} we obtain, for every $\omega_{B^mE^m}\ge0$ and $\nu=(V^{\otimes m})^\dagger\omega_{B^mE^m}V^{\otimes m}$,
\bb
\rel{\widetilde Q_2}{\E^{\otimes m}(\nu)}{\gamma_q^{\otimes m}}
&=F_{a_p}(\nu)\\
&\le F_{1/3}(\omega_{B^m})\\
&\le F_1(\omega_{B^m})\\
&=2^m\Tr\big[\omega_{B^m}^2\big]\\
&=\rel{\widetilde Q_2}{\omega_{B^m}}{\pi_B^{\otimes m}}\, .
\label{depolarising_tensorised_comparison}
\ee
For the last two equalities, we use Pauli orthogonality and $\pi_B=\mathds{1}/2$. This is precisely~\eqref{eq_core}.

\subsection{The one-qubit lower bound}

\begin{lemma}[(Compression and the Schur complement)]\label{schur_compression_lemma}
Let $V\colon A\to BE$ be an isometry and let $T$ be a positive definite operator on $BE$. Then
\bb
V\big(V^\dagger T^{-1}V\big)^{-1}V^\dagger\le T\, .
\label{weighted_projector_inequality}
\ee
In particular, for $L>0$ on $B$ and $\omega_{BE}\ge0$, writing $\nu_A=V^\dagger\omega_{BE}V$ and $\omega_B=\Tr_E[\omega_{BE}]$, we have
\bb
\Tr[\omega_BL]\ge\Tr\!\left[\nu_A\big(V^\dagger(L^{-1}\otimes\mathds{1}_E)V\big)^{-1}\right].
\label{eq_harm}
\ee
\end{lemma}
\begin{proof}
We write the block matrix as a Gram matrix:
\bb
\begin{pmatrix}T&V\\V^\dagger&V^\dagger T^{-1}V\end{pmatrix}
=\begin{pmatrix}T^{1/2}\\V^\dagger T^{-1/2}\end{pmatrix}
\begin{pmatrix}T^{1/2}&T^{-1/2}V\end{pmatrix}\ge0\, .
\label{schur_compression_gram}
\ee
Since $V^\dagger T^{-1}V>0$, by taking its Schur complement we obtain~\eqref{weighted_projector_inequality}. By setting $T=L\otimes\mathds{1}_E$ and taking the trace against $\omega_{BE}$, we obtain~\eqref{eq_harm}.
\end{proof}

\begin{lemma}[(One-qubit comparison)]\label{lem_dep}
Let $V\colon A\to B\otimes E$ be a Stinespring isometry for the qubit depolarising channel $\D_p$ with $0\le p\le0.0444$. Then $a_p=2\sqrt{p(1-p)/3}+2p/3<1/3$, and for $\omega_B=\Tr_E[\omega_{BE}]$ we have
\bb
F_{a_p}(V^\dagger\omega_{BE}V)\le F_{1/3}(\omega_B)\qquad(\omega_{BE}\ge0)\, .
\label{depolarising_local_comparison}
\ee
\end{lemma}
\begin{proof}
All terminating decimals in this proof are exact. Put $p_0=0.0444$ and $b=0.26745$. The weight $a_p$ increases on $[0,p_0]$, and $a_{p_0}<b<1/3$ because $b>2p_0/3$ and
\bb
(b-2p_0/3)^2-4p_0(1-p_0)/3=0.0000011025>0\, .
\label{depolarising_weight_certificate}
\ee
Fix $\omega_{BE}\ge0$ and write $\nu_A=V^\dagger\omega_{BE}V$. If $\nu_A=0$, the comparison is immediate. Otherwise, by homogeneity we may rescale $\omega_{BE}$ so that $\Tr[\nu_A]=1$. We choose an eigenbasis in which $\nu_A=(\mathds{1}+rZ)/2$ with $0\le r\le1$. This choice is permitted because the depolarising channel is covariant under all qubit unitaries and the scalar-weight Pauli forms are invariant under a change of qubit basis.

Set $s=1-4p/3$, $x=11/40$, $u=xr$ and $z=r^2$. We take $L=\mathds{1}+uZ$ in~\eqref{eq_harm}. Since $L^{-1}=(\mathds{1}-uZ)/(1-u^2)$ and $V^\dagger(Z\otimes\mathds{1}_E)V=sZ$, we obtain
\bb
\Tr[\omega_BL]
&\ge\Tr\!\left[\nu_A\frac{(1-u^2)(\mathds{1}+suZ)}{1-s^2u^2}\right]\\
&=\frac{(1-x^2z)(1+sxz)}{1-s^2x^2z}\, .
\label{depolarising_test_expectation}
\ee
We denote the final expression by $h_s(z)$. By Cauchy--Schwarz applied to $(\Tr[\omega_B],\Tr[Z\omega_B]/\sqrt3)$ and $(1,\sqrt3u)$,
\bb
\big(\Tr[\omega_BL]\big)^2\le(1+3x^2z)F_{1/3}(\omega_B)\, .
\label{depolarising_receiver_cauchy}
\ee
For $s_0\le s\le1$, where $s_0=1-4p_0/3=0.9408$, the numerator of $h_s(z)$ is nonnegative and increasing in $s$, while its positive denominator decreases. It therefore suffices to prove
\bb
h_{s_0}(z)\ge g(z)\coloneqq\sqrt{(1+bz)(1+3x^2z)}\qquad(0\le z\le1)\, .
\label{local_scalar_comparison}
\ee
Indeed, by combining this with~\eqref{depolarising_test_expectation} and~\eqref{depolarising_receiver_cauchy}, we obtain $F_{1/3}(\omega_B)\ge1+bz\ge1+a_pz=F_{a_p}(\nu_A)$.

Put $v=s_0x$. By differentiating twice, we find
\bb
-h_{s_0}''(z)&=\frac{2(x^2-v^2)(v+v^2)}{(1-v^2z)^3}\ge2(x^2-v^2)(v+v^2)>0.005,\\
-g''(z)&=\frac{(b-3x^2)^2}{4g(z)^3}\le\frac{(b-3x^2)^2}{4}<0.0005\, .
\label{local_concavity_certificate}
\ee
Thus $h_{s_0}-g$ is concave, so we need only check its endpoints. Both functions equal one at $z=0$. At $z=1$, we have $h_{s_0}(1)=(1-x^2)/(1-v)$ and
\bb
(1-x^2)^2-(1+b)(1-v)^2(1+3x^2)=0.0000013069706456>0\, .
\label{local_endpoint_certificate}
\ee
By concavity, we bound $h_{s_0}-g$ below by the chord joining these nonnegative endpoint values and prove the comparison. The proof also gives the stronger bound $F_b(V^\dagger\omega_{BE}V)\le F_{1/3}(\omega_B)$ with $a_p<b$ throughout the interval.
\end{proof}

\begin{proof}[Proof of Theorem~\ref{th_dep}]
By Lemma~\ref{lem_dep}, we have the one-qubit comparison required for~\eqref{depolarising_tensorised_comparison}. By Lemma~\ref{lem_filter} and~\eqref{eq_loss}, we therefore obtain, for every input $\rho_{A^n}$,
\bb
\ic(\rho_{A^n},\D_p^{\otimes n})\le n[1-H(q)]=n[1-h_2(p)-p\log3]\, .
\label{depolarising_all_inputs_bound}
\ee
The maximally mixed input attains equality by~\eqref{pauli_product_coherent_information}. By~\eqref{eq_LSD}, we conclude the capacity formula.
\end{proof}

\section{Proof of additivity for general low-noise channels}\label{sec_general}

Why should the product of a one-copy maximiser remain optimal against an entangled input? We answer this question by first translating optimality into a comparison of relative entropies, and then proving that comparison through three quadratic inequalities. By applying an entropic form of Bennett's inequality to two local measurement outcomes, we bound the environment's quadratic expression. We then construct a recovery channel from $B$ to $A$ and prove that the same coefficient is valid in the comparison on arbitrary joint operators. A scalar calculation in Lemma~\ref{general_scalar_compatibility_lemma} certifies the threshold $1/(12d^2)$.

\subsection{A full-rank maximiser of the single-use coherent information}

Let $\NN\colon A\to B$ have input dimension $d\ge2$ and finite output dimension, let $V\colon A\to B\otimes E$ be a Stinespring isometry, and let $\E$ be its complementary channel. We choose a one-copy maximiser $\tau_A$, which exists by continuity on the compact input state space, and assume
\bb
 \log d-\ic(\NN)\le\frac1{12d^2}.
 \label{general_near_maximal_assumption}
\ee
In a fixed basis, we take the canonical purification $\psi_{RA}=\ketbra{\psi}_{RA}$ of $\tau_A$ and put
\bb
 |\varphi\rangle_{RBE}\coloneqq(\mathds{1}_R\otimes V)|\psi\rangle_{RA},\qquad
 \varphi_{RBE}\coloneqq\ketbra{\varphi}_{RBE}\, .
 \label{general_decoupling_states}
\ee
By purity, $I(R:E)_\varphi=H(A)_\tau-\ic(\tau_A,\NN)$, and hence
\bb
 \log d-\ic(\NN)=D(\tau_A\|\mathds{1}_A/d)+I(R:E)_\varphi\, .
 \label{eq_twoparts}
\ee
Both terms are nonnegative. For the one-copy estimates, we write $D_{\rm e}\coloneqq(\ln2)D$ and $I_{\rm e}\coloneqq(\ln2)I$ for relative entropy and mutual information in nats, and define
\bb
 z\coloneqq d\sqrt{\tfrac12\, D_{\rm e}(\tau_A\|\mathds{1}_A/d)}\, .
 \label{general_input_parameter}
\ee
By quantum Pinsker's inequality~\cite{WATROUS} and the bound $\|X\|_\infty\le\|X\|_1/2$ for traceless Hermitian $X$, we obtain $\|\tau_A-\mathds{1}_A/d\|_\infty\le z/d$. Consequently,
\bb
 \frac{1-z}{d}\mathds{1}_A\le\tau_A\le\frac{1+z}{d}\mathds{1}_A.
 \label{general_recovery_input_bound}
\ee
By~\eqref{eq_twoparts} and the hypothesis, $z^2\le(\ln2)/24<1$.
In particular, $\tau_A$ is full rank. We henceforth take $B=\supp\NN(\tau_A)$ and $E=\supp\E(\tau_A)$: these spaces contain every physical output, because every input is bounded above by a multiple of $\tau_A$. All inverse powers act on these supports, and arbitrary joint test operators range over their tensor product. We will use the lower bound on $\tau_A$ in the transpose trick and the upper bound when constructing positive Haar tests.

Full rank allows us to vary the input in both directions about $\tau_A$. We use this fact to compare the two relative entropies.

\begin{lemma}[(Coherent information at a full-rank maximiser)]\label{general_deficit_lemma}
Let $\tau_A$ be a full-rank maximiser of the single-use coherent information of $\NN$, and let $\E$ be complementary to $\NN$. For every integer $n\ge1$ and every state $\rho_{A^n}$, write
\bb
 \rho_{B^n}\coloneqq\NN^{\otimes n}(\rho_{A^n}),\qquad \rho_{E^n}\coloneqq\E^{\otimes n}(\rho_{A^n}).
 \label{general_stationary_outputs}
\ee
Then
\bb
 n\ic(\tau_A,\NN)-\ic(\rho_{A^n},\NN^{\otimes n})
 =\rel{D}{\rho_{B^n}}{\NN(\tau_A)^{\otimes n}}-\rel{D}{\rho_{E^n}}{\E(\tau_A)^{\otimes n}}.
 \label{eq_deficit}
\ee
\end{lemma}

\begin{proof}
Fix any state $\rho_A$. Since $\tau_A$ has full rank, $\tau_A+s(\rho_A-\tau_A)$ is a state for all sufficiently small $|s|$. The function $s\mapsto\ic(\tau_A+s(\rho_A-\tau_A),\NN)$ attains its maximum at $s=0$, so its derivative there vanishes. Using the entropy derivative~\cite{Bha}, we obtain
\bb
 -\Tr[\rho_B\log\NN(\tau_A)]+\Tr[\rho_E\log\E(\tau_A)]=\ic(\tau_A,\NN).
 \label{general_stationary_expectation}
\ee
The logarithm of each product reference is the sum of the individual logarithms acting on the respective copies. By applying~\eqref{general_stationary_expectation} to each input marginal and summing, we obtain $n\ic(\tau_A,\NN)$. By expanding the two relative entropies, we now prove~\eqref{eq_deficit}.
\end{proof}

\subsection{The three one-copy comparisons}

For our maximiser, $\ic(\tau_A,\NN)=\ic(\NN)$. By~\eqref{eq_deficit} and Lemma~\ref{lem_filter}, we need to prove~\eqref{eq_core}. At one use this reads
\bb
 \rel{\widetilde Q_2}{\E(V^\dagger\omega_{BE}V)}{\E(\tau_A)}\le\rel{\widetilde Q_2}{\omega_B}{\NN(\tau_A)}\qquad(\omega_{BE}\ge0).
 \label{general_one_use_target}
\ee
For an arbitrary positive $\omega_{BE}$, we take its compression $\nu_A\coloneqq V^\dagger\omega_{BE}V$ and put $t\coloneqq\Tr[\nu_A]$. We then define
\bb
 X_A\coloneqq\nu_A-t\tau_A.
 \label{general_local_compression}
\ee
Thus $X_A$ is traceless for every value of $t$. We seek one recovery channel $\R:B\to A$ and fixed coefficients $b,s$ such that
\bb
 \rel{\widetilde Q_2}{\E(\nu_A)}{\E(\tau_A)}
 &\leqt{(a)}t^2+b\|X_A\|_2^2\\
 &\leqt{(b)}(\Tr[\omega_B])^2+s\big\|\R\big(\omega_B-(\Tr[\omega_B])\NN(\tau_A)\big)\big\|_2^2\\
 &\leqt{(c)}\rel{\widetilde Q_2}{\omega_B}{\NN(\tau_A)}.
 \label{general_three_comparisons}
\ee
We will prove (a) for every Hermitian input argument, (c) for every Hermitian receiver argument, and (b) for every positive joint operator. Only the middle inequality requires Lemma~\ref{lem_tensor}.

\subsection{The environment estimate from local measurements}

We first bound the environment's response to a traceless perturbation of $\tau_A$. For a positive definite state $\sigma$ and Hermitian $T$, by expanding the square we obtain
\bb
 \widetilde Q_2(T\|\sigma)=(\Tr[T])^2+\rel{\widetilde Q_2}{T-(\Tr[T])\sigma}{\sigma}.
 \label{general_quadratic_centring}
\ee
Consequently, for $t=\Tr[T]$ and $X_A=T-t\tau_A$,
\bb
 \rel{\widetilde Q_2}{\E(T)}{\E(\tau_A)}=t^2+\big\|\E(\tau_A)^{-1/4}\E(X_A)\E(\tau_A)^{-1/4}\big\|_2^2.
 \label{general_environment_centring}
\ee
We will express the second term for $\|X_A\|_2=1$ as the mean of a product of two measurement outcomes. The following consequence of Bennett's inequality bounds this mean in terms of mutual information.

\begin{lemma}[(Entropic consequence of Bennett~{\cite[proof of Theorem~2.9]{BLM13}})]\label{general_entropic_bennett_lemma}
Let $P,Q$ be probability laws on a finite set and let $Z$ be real-valued. Suppose that $\EE_Q[Z]=0$, $\EE_Q[Z^2]\le v$, $Z\le M$ and $\EE_P[Z]\ge0$, where $v,M>0$, and let $D_{\rm e}$ use natural logarithms. Define
\bb
 g(u)\coloneqq(1+u)\ln(1+u)-u\qquad(u\ge0).
 \label{general_bennett_function}
\ee
Then
\bb
 \frac{v}{M^2}g\!\left(\frac{M\EE_P[Z]}v\right)\le D_{\rm e}(P\|Q).
 \label{general_entropic_bennett}
\ee
\end{lemma}

\begin{proof}
If $D_{\rm e}(P\|Q)=\infty$, the claim is immediate. Otherwise, for $\theta\ge0$ put $G=\theta Z/M$. By nonnegativity of relative entropy with respect to the probability law proportional to $e^GQ$, we obtain $D_{\rm e}(P\|Q)\ge\EE_P[G]-\ln\EE_Q[e^G]$. By Bennett's exponential-moment bound, $\ln\EE_Q[e^G]\le(v/M^2)(e^\theta-1-\theta)$. Taking $\theta=\ln(1+M\EE_P[Z]/v)$ proves~\eqref{general_entropic_bennett}.
\end{proof}

The next estimate is where the constant $12$ enters. We use it to show that the coefficient obtained from recovery is large enough for the environment bound.

\begin{lemma}[(The scalar bound for the threshold)]\label{general_scalar_compatibility_lemma}
Let $d\ge2$ be an integer and let $z,q\ge0$ satisfy $2z^2+q\le(\ln2)/12$. Put $w=1-1/d$ and
\bb
 \alpha=1-\frac{q}{2(1-z)},\qquad b=\frac{\alpha^2}{1+(1+1/d)(1+z)^2}.
 \label{general_scalar_coefficients}
\ee
Then $0<\alpha\le1$ and $q/(1-z)^2\le g(wb)/w^2$, where $g(u)=(1+u)\ln(1+u)-u$.
\end{lemma}

\begin{proof}
Put $y=\sqrt{q/2}$. Then $y^2+z^2\le(\ln2)/24$, so $y,z<1/4$ and $0<\alpha=1-y^2/(1-z)\le1$. For $u\ge0$, by Jensen's inequality for the density $2(1-t)$ on $[0,1]$, we obtain
\bb
 g(u)&=u^2\int_0^1\frac{1-t}{1+ut}\,dt\\
 &\ge\frac{u^2}{2(1+u/3)}.
 \label{general_bennett_rational_bound}
\ee
Since $\sqrt{1+wb/3}\le1+wb/6$, it suffices to show $2y(1/b+w/6)\le1-z$. The expression $1/b+w/6$ is affine in $1/d$ with positive slope $(1+z)^2/\alpha^2-1/6$. At $d=2$ the desired inequality becomes
\bb
 y(5+6z+3z^2)\le(1-z-y/6)\alpha^2.
 \label{general_scalar_qubit_target}
\ee
The factor $1-z-y/6$ is positive. By $(1-a)^2\ge1-2a$ with $a=y^2/(1-z)$, we bound the right-hand side below by $1-z-y/6-2y^2$. Using $6yz\le y^2+9z^2$ and $3y\le1$, we need only show
\bb
 \frac{31}{6}y+z+3y^2+10z^2\le1.
 \label{general_scalar_polynomial_target}
\ee
By completing two squares, we obtain
\bb
 \frac{31}{6}y+z+3y^2+10z^2
 &=19(y^2+z^2)+\left(\frac{31}{48}\right)^2+\frac1{36}-\left(4y-\frac{31}{48}\right)^2-\left(3z-\frac16\right)^2\\
 &\le\frac{19\ln2}{24}+\left(\frac{31}{48}\right)^2+\frac1{36}\\
 &<1,
 \label{general_scalar_completed_squares}
\ee
where $\ln2<7/10$ follows by summing the first four terms of the exponential series at $7/10$. Indeed, these terms sum to $12013/6000>2$, and replacing $\ln2$ by $7/10$ in the last bound gives $11509/11520<1$. This proves the inequality also when $2z^2+q=(\ln2)/12$.
\end{proof}

\begin{lemma}[(Environment estimate)]\label{general_environment_bound_lemma}
Let $\NN\colon A\to B$ have complementary channel $\E$ and input dimension $d\ge2$. Suppose that a full-rank state $\tau_A$ satisfies $\ic(\tau_A,\NN)\ge\log d-1/(12d^2)$. Let $\psi_{RA}$ be its canonical purification and $\varphi_{RBE}$ its image under the Stinespring isometry. With $z=d\sqrt{(\ln2)D(\tau_A\|\pi_A)/2}$, put
\bb
 b\coloneqq\frac{\left(1-\dfrac{d^2(\ln2)I(R:E)_\varphi}{2(1-z)}\right)^2}{1+\dfrac{d+1}{d}(1+z)^2}.
 \label{general_comparison_coefficients}
\ee
Then every traceless Hermitian $X_A$ satisfies
\bb
 \rel{\widetilde Q_2}{\E(X_A)}{\E(\tau_A)}\le b\|X_A\|_2^2.
 \label{general_environment_bound}
\ee
\end{lemma}

\begin{proof}
By homogeneity we may take $\|X_A\|_2=1$. Put $|\Gamma\rangle_{RA}=\sum_i|i\rangle_R|i\rangle_A$ and $\Gamma_{RA}=\ketbra{\Gamma}_{RA}$. In the chosen basis, $\psi_R=(\tau_A^{\mathsf T})_R$ and
\bb
 \psi_{RA}=\big([(\tau_A^{1/2})^{\mathsf T}]_R\otimes\mathds{1}_A\big)\Gamma_{RA}\big([(\tau_A^{1/2})^{\mathsf T}]_R\otimes\mathds{1}_A\big).
 \label{general_canonical_purification_definition}
\ee
By the transpose trick, we obtain
\bb
 X_A&=\Tr_R\!\left[\big(\big(\tau_A^{-1/2}X_A\tau_A^{-1/2}\big)^{\mathsf T}\otimes\mathds{1}_A\big)\psi_{RA}\right],\\
 \E(X_A)&=\Tr_R\!\left[\big(\big(\tau_A^{-1/2}X_A\tau_A^{-1/2}\big)^{\mathsf T}\otimes\mathds{1}_E\big)\varphi_{RE}\right].
 \label{general_reference_observable}
\ee
We can read the second identity as an expectation by the Born rule. Imagine measuring the two local Hermitian observables
\bb
 \big[\big(\tau_A^{-1/2}X_A\tau_A^{-1/2}\big)^{\mathsf T}\big]_R,\qquad
 \E(\tau_A)^{-1/2}\E(X_A)\E(\tau_A)^{-1/2}
 \label{general_environment_measurements}
\ee
on $R$ and $E$, with outcomes $x,y$. Let $P$ be their joint law on $\varphi_{RE}$ and $Q=P_x\otimes P_y$ their law on $\varphi_R\otimes\varphi_E$. By transposition and cyclicity, $\EE_P[x]=\Tr[X_A]=0$. Put $J=\rel{\widetilde Q_2}{\E(X_A)}{\E(\tau_A)}$. By pairing the second line of~\eqref{general_reference_observable} with the environment observable, we obtain
\bb
 \EE_P[xy]&=\Tr\big[\E(X_A)\E(\tau_A)^{-1/2}\E(X_A)\E(\tau_A)^{-1/2}\big]\\
 &=J,\\
 \EE_Q[xy]&=0.
 \label{general_environment_pairing}
\ee
By data processing under the local measurements,
\bb
 D_{\rm e}(P\|Q)&=I_{\rm e}(x:y)\\
 &\le I_{\rm e}(R:E)_\varphi.
 \label{general_environment_measured_information}
\ee
Put $h\coloneqq\|\tau_A^{-1}\|_\infty$ and $w\coloneqq1-1/d$. For a traceless Hermitian $X_A$ with $\|X_A\|_2=1$, Cauchy--Schwarz on the other $d-1$ eigenvalues gives $\|X_A\|_\infty^2\le w$. Since $\tau_A\ge\mathds{1}_A/h$, we have
\bb
 -h\sqrt w\,\tau_A\le X_A\le h\sqrt w\,\tau_A.
 \label{general_environment_order_bound}
\ee
By sandwiching with $\tau_A^{-1/2}$, we obtain $|x|\le h\sqrt w$. By applying $\E$ before sandwiching with $\E(\tau_A)^{-1/2}$, we likewise obtain $|y|\le h\sqrt w$.

For the second moments under $Q$, we calculate first on $R$. By transposing the trace and cancelling the outside square roots through cyclicity, we obtain
\bb
 \EE_Q[x^2]
 &=\Tr\!\left[\tau_A^{\mathsf T}\big(\big(\tau_A^{-1/2}X_A\tau_A^{-1/2}\big)^{\mathsf T}\big)^2\right]\\
 &=\Tr\big[\tau_A\big(\tau_A^{-1/2}X_A\tau_A^{-1/2}\big)^2\big]\\
 &=\Tr\big[X_A\tau_A^{-1}X_A\big].
 \label{general_reference_second_moment}
\ee
On Eve we similarly cancel the outside inverse square roots, then apply the weighted Schwarz inequality for the two-positive map $\E$~\cite[Eq.~(1)]{CMH23}, and finally use trace preservation:
\bb
 \EE_Q[y^2]
 &=\Tr\!\left[\E(\tau_A)\big(\E(\tau_A)^{-1/2}\E(X_A)\E(\tau_A)^{-1/2}\big)^2\right]\\
 &=\Tr\big[\E(X_A)\E(\tau_A)^{-1}\E(X_A)\big]\\
 &\leqt{(i)}\Tr\big[\E(X_A\tau_A^{-1}X_A)\big]\\
 &=\Tr\big[X_A\tau_A^{-1}X_A\big].
 \label{general_environment_second_moment}
\ee
In (i) we use the cited Schwarz inequality, with the inverse on the reference support. Both second moments are therefore at most $h$, because $\|X_A\|_2=1$. By independence under $Q$, we have $\EE_Q[x^2y^2]\le h^2$. We now apply Lemma~\ref{general_entropic_bennett_lemma} with
\bb
 Z=xy,\qquad M=wh^2,\qquad v=h^2.
 \label{general_bennett_substitution}
\ee
By~\eqref{general_environment_pairing} and~\eqref{general_environment_measured_information}, we conclude that
\bb
 \frac{g(wJ)}{w^2}\le h^2I_{\rm e}(R:E)_\varphi.
 \label{general_environment_bennett_bound}
\ee
To compare this with Bob's coefficient, apply Lemma~\ref{general_scalar_compatibility_lemma} with $q=d^2I_{\rm e}(R:E)_\varphi$. Its hypothesis is precisely
\bb
 2z^2+q=d^2(\ln2)(\log d-\ic(\tau_A,\NN))\le\frac{\ln2}{12}.
 \label{general_scalar_budget}
\ee
With this choice of $q$, the coefficient $b$ in~\eqref{general_scalar_coefficients} is exactly the one in~\eqref{general_comparison_coefficients}. Since $h\le d/(1-z)$, we therefore obtain
\bb
 h^2I_{\rm e}(R:E)_\varphi
 &\le\frac{q}{(1-z)^2}\\
 &\le\frac{g(wb)}{w^2}.
 \label{general_environment_compatibility}
\ee
Since $g$ is strictly increasing on $[0,\infty)$, by combining~\eqref{general_environment_bennett_bound} and~\eqref{general_environment_compatibility} we obtain $J\le b$. By restoring homogeneity, we prove~\eqref{general_environment_bound} and hence (a) by~\eqref{general_environment_centring}.
\end{proof}

\subsection{Recovering the input from the receiver}

We now choose the coefficient on Bob's side as
\bb
 s\coloneqq\frac{d}{(d+1)(1+z)^2}.
 \label{general_receiver_coefficient}
\ee
With this choice the Haar tests below are positive by~\eqref{general_recovery_input_bound}. To relate $s$ to $b$, write
\bb
 \alpha=1-\frac{d^2I_{\rm e}(R:E)_\varphi}{2(1-z)},\qquad b=\frac{\alpha^2s}{1+s}.
 \label{general_receiver_margin}
\ee
By Lemma~\ref{general_scalar_compatibility_lemma} and~\eqref{general_scalar_budget}, we have $0<\alpha\le1$. We first show why this choice of $b$ works on arbitrary positive joint operators, then construct the required recovery channel.

\begin{lemma}\label{general_gentle_comparison_lemma}
Let $\NN\colon A\to B$ have Stinespring isometry $V\colon A\to B\otimes E$, and let $\tau_A$ be a full-rank state. Restrict $B$ to the support of $\NN(\tau_A)$. Take $0<\alpha\le1$ and $0<s\le1$, and put $b=\alpha^2s/(1+s)$. If a channel $\R:B\to A$ satisfies $\|(\R\circ\NN)(X_A)\|_2\ge\alpha\|X_A\|_2$ for every traceless Hermitian $X_A$, then (b) in~\eqref{general_three_comparisons} holds for all positive $\omega_{BE}$. For any channel $\R:B\to A$, (c) holds for every Hermitian receiver argument.
\end{lemma}

\begin{proof}
By homogeneity, take $\Tr[\omega_{BE}]=1$. The comparison still needed for an arbitrary joint state is
\bb
 t^2+b\big\|V^\dagger\omega_{BE}V-t\tau_A\big\|_2^2\le1+s\big\|\R(\omega_B-\NN(\tau_A))\big\|_2^2.
 \label{general_middle_normalised_target}
\ee
For $t=\Tr\big[V^\dagger\omega_{BE}V\big]>0$, the normalised state after projecting onto the image of $V$ is $V\rho_AV^\dagger$, where $\rho_A=V^\dagger\omega_{BE}V/t$. By the normalised gentle measurement lemma~\cite[Lemma~6.15]{KHATRI} and trace norm contraction, we obtain
\bb
 \|\omega_{BE}-V\rho_AV^\dagger\|_1&\le2\sqrt{1-t},\\
 \|\omega_B-\NN(\rho_A)\|_1&\le2\sqrt{1-t}.
 \label{general_gentle_measurement}
\ee
The recovered difference of the two normalised states is Hermitian and traceless. Its positive and negative parts have equal trace, so its Hilbert--Schmidt norm is at most its trace norm divided by $\sqrt2$. Therefore
\bb
 \big\|\R(\NN(\rho_A)-\omega_B)\big\|_2
 &\le\frac1{\sqrt2}\big\|\R(\NN(\rho_A)-\omega_B)\big\|_1\\
 &\le\frac1{\sqrt2}\|\NN(\rho_A)-\omega_B\|_1\\
 &\le\sqrt{2(1-t)}.
 \label{general_gentle_recovered_error}
\ee
Locally write $y\coloneqq\|\R(\omega_B-\NN(\tau_A))\|_2$. By applying limited contractivity to $\rho_A-\tau_A$, multiplying by $t$, and adding and subtracting $\R(\omega_B)$, we obtain
\bb
 \alpha\big\|V^\dagger\omega_{BE}V-t\tau_A\big\|_2
 &\le ty+\sqrt2\,t\sqrt{1-t}\\
 &\le ty+\sqrt{1-t^2}.
 \label{general_local_norm_comparison}
\ee
In the second inequality we used $2t^2\le1+t$ on $[0,1]$. The difference of the scalar terms in~\eqref{general_middle_normalised_target} is $1-t^2$; by Cauchy--Schwarz we can absorb the error into precisely that difference:
\bb
 \big(ty+\sqrt{1-t^2}\big)^2
 &\le(sy^2+1-t^2)(t^2/s+1)\\
 &\le(sy^2+1-t^2)(1+1/s).
 \label{general_gentle_cauchy_schwarz}
\ee
Using $b=\alpha^2s/(1+s)$, we conclude that
\bb
 b\big\|V^\dagger\omega_{BE}V-t\tau_A\big\|_2^2\le s\big\|\R(\omega_B-\NN(\tau_A))\big\|_2^2+1-t^2.
 \label{general_local_margin}
\ee
By adding $t^2$ we obtain~\eqref{general_middle_normalised_target}. At $t=0$ the compression vanishes and the same inequality is immediate; by undoing normalisation we prove (b) for every positive joint operator.

For (c), the remaining target is
\bb
 (\Tr[Y_B])^2+s\big\|\R\big(Y_B-(\Tr[Y_B])\NN(\tau_A)\big)\big\|_2^2\le\rel{\widetilde Q_2}{Y_B}{\NN(\tau_A)}\qquad(Y_B=Y_B^\dagger).
 \label{general_receiver_target}
\ee
Put $Z_B\coloneqq Y_B-(\Tr[Y_B])\NN(\tau_A)$. By trace norm contraction and Schatten--H\"older~\cite{WATROUS,Bha}, we have
\bb
 \|\R(Z_B)\|_2
 &\le\|\R(Z_B)\|_1\\
 &\le\|Z_B\|_1\\
 &=\big\|\NN(\tau_A)^{1/4}\big[\NN(\tau_A)^{-1/4}Z_B\NN(\tau_A)^{-1/4}\big]\NN(\tau_A)^{1/4}\big\|_1\\
 &\le\big\|\NN(\tau_A)^{1/4}\big\|_4^2\big\|\NN(\tau_A)^{-1/4}Z_B\NN(\tau_A)^{-1/4}\big\|_2\\
 &=\sqrt{\rel{\widetilde Q_2}{Z_B}{\NN(\tau_A)}}.
 \label{general_outer_receiver_bound}
\ee
The fourth-norm factor is one. By squaring, multiplying the smaller side by $s\le1$, and adding $(\Tr[Y_B])^2$, we obtain~\eqref{general_receiver_target} from~\eqref{general_quadratic_centring}. Thus (c) holds on every Hermitian argument, and limited contractivity is the sole remaining hypothesis for the one-copy comparison.
\end{proof}

\begin{lemma}[(Limited contractivity on traceless operators)]\label{lem_recovery}
Let $A,B,E$ be finite-dimensional systems with $d\coloneqq\dim A\ge2$, let $\NN\colon A\to B$ be a channel with Stinespring isometry $V\colon A\to B\otimes E$, and let $\tau_A>0$ be a state. Take a canonical purification $\psi_{RA}=\ketbra{\psi}_{RA}$ of $\tau_A$ on a copy $R$ of $A$ and set $\varphi_{RBE}=(\mathds{1}_R\otimes V)\psi_{RA}(\mathds{1}_R\otimes V^\dagger)$. With mutual information measured in bits, there is a channel $\R:B\to A$ such that
\bb
 \R(\NN(\tau_A))=\tau_A
 \label{general_recovery_reference_condition}
\ee
and, simultaneously for every traceless Hermitian $X_A$,
\bb
 \|(\R\circ\NN)(X_A)\|_2\ge\left(1-\frac d2\|\tau_A^{-1}\|_\infty(\ln2)I(R:E)_\varphi\right)\|X_A\|_2.
 \label{general_recovery_lower_bound}
\ee
The channel $\R$ depends only on $\tau_A$ and $\NN$. We may restrict $B$ to $\supp\NN(\tau_A)$ and extend $\R$ as a channel on its orthogonal complement. The displayed bound is useful when its coefficient is positive; no low-noise hypothesis is needed for its validity.
\end{lemma}

\begin{proof}
We write $D_{\rm e}^{\mathrm M}(\rho\|\sigma)$ for the supremum of classical relative entropy in nats over all finite measurements on $\rho,\sigma$~\cite{Berta2017} (see also~\cite[Eq.~(80)]{RubboliEtAl2026}). We use the measured relative entropy form of universal recoverability~\cite[Corollary~4.2]{Sutter2017}. For a channel $\Phi$ and reference state $\sigma$, its averaged rotated Petz map $\mathcal{R}_{\sigma,\Phi}$ recovers $\sigma$ exactly and, whenever $\supp\rho\subseteq\supp\sigma$, satisfies
\bb
 D_{\rm e}(\rho\|\sigma)-D_{\rm e}(\Phi(\rho)\|\Phi(\sigma))\ge\rel{D_{\rm e}^{\mathrm M}}{\rho}{(\mathcal{R}_{\sigma,\Phi}\circ\Phi)(\rho)}.
 \label{general_universal_recoverability}
\ee
We make the substitutions
\bb
 \rho\longmapsto\psi_{RA},\qquad \sigma\longmapsto\psi_R\otimes\tau_A,\qquad \Phi\longmapsto\id_R\otimes\NN.
 \label{general_recovery_substitutions}
\ee
The reference is full rank, so the support condition holds. By expanding the two relative entropies and using purity of $\varphi_{RBE}$, we identify the difference in bits as
\bb
 I(R:A)_\psi-I(R:B)_\varphi
 &=2H(R)_\varphi-[H(R)_\varphi+H(B)_\varphi-H(E)_\varphi]\\
 &=I(R:E)_\varphi.
 \label{general_recovery_information_loss}
\ee
For a product reference and identity on $R$, each rotated Petz map factors as $\id_R\otimes$ the corresponding rotated map for $(\tau_A,\NN)$. Indeed, when we insert the product reference in the formula for the rotated Petz map, the powers of $\psi_R$ cancel. Their average therefore has the form $\id_R\otimes\R$, and $\R(\NN(\tau_A))=\tau_A$. We work on the output reference support, where this recovery is trace preserving. By~\eqref{general_universal_recoverability}, we obtain
\bb
 \Rel{D_{\rm e}^{\mathrm M}}{\psi_{RA}}{(\id_R\otimes(\R\circ\NN))(\psi_{RA})}\le I_{\rm e}(R:E)_\varphi.
 \label{general_recovered_purification}
\ee
To bound the norm of the recovered perturbation, it suffices to bound its component along the original perturbation. In an eigenbasis of the perturbation this component depends only on the transition probabilities between basis vectors.

Write $\mathcal{M}=\R\circ\NN$ and let $K_j$ be Kraus operators for $\mathcal{M}$. Testing the two states in~\eqref{general_recovered_purification} with the projection $\psi_{RA}$ gives
\bb
 -\ln F\le I_{\rm e}(R:E)_\varphi,
 \label{general_recovery_fidelity_bound}
\ee
where
\bb
 F&=\Tr\big[\psi_{RA}(\id_R\otimes\mathcal{M})(\psi_{RA})\big]\\
 &=\sum_j|\Tr[\tau_AK_j]|^2.
 \label{general_recovery_fidelity}
\ee
Indeed, this test succeeds with certainty on the first state and with probability $F$ on the second. Put $c_j=\Tr[\tau_AK_j]$ and $h=\|\tau_A^{-1}\|_\infty$. Since $\tau_A\ge\mathds{1}_A/h$ and $\sum_jK_j^\dagger K_j=\mathds{1}_A$, we obtain
\bb
 \sum_j\|K_j-c_j\mathds{1}_A\|_2^2
 &\le h\sum_j\big\|(K_j-c_j\mathds{1}_A)\tau_A^{1/2}\big\|_2^2\\
 &=h(1-F)\\
 &\le hI_{\rm e}(R:E)_\varphi.
 \label{general_kraus_error}
\ee
Now diagonalise $X_A$ with eigenvalues $x_i$. By trace preservation, $\sum_{j,i}|(K_j)_{ik}|^2=1$ for each $k$, so
\bb
 \Tr\big[X_A(X_A-\mathcal{M}(X_A))\big]=\sum_{j,i,k}x_k(x_k-x_i)|(K_j)_{ik}|^2.
 \label{general_kraus_diagonal_expansion}
\ee
The terms with $i=k$ vanish. For $i\ne k$ we have $|x_k(x_k-x_i)|\le(d/2)\|X_A\|_2^2$. For $d=2$ this follows from $x_i=-x_k$, and for $d\ge3$ from $|x_k|\le\|X_A\|_2$ and $|x_k-x_i|\le\sqrt2\|X_A\|_2$. Subtracting $c_j\mathds{1}_A$ leaves the off-diagonal entries of $K_j$ unchanged. Hence, by~\eqref{general_kraus_error}, we obtain
\bb
 \|X_A\|_2\|\mathcal{M}(X_A)\|_2
 &\ge\Tr[X_A\mathcal{M}(X_A)]\\
 &\ge\left[1-\frac d2 hI_{\rm e}(R:E)_\varphi\right]\|X_A\|_2^2.
 \label{general_recovery_norm_margin}
\ee
This proves~\eqref{general_recovery_lower_bound} for the same recovery channel in every direction. To extend the recovery off $\supp\NN(\tau_A)$, we discard the off-diagonal blocks and prepare a fixed state on the orthogonal complement.
\end{proof}

Since $\|\tau_A^{-1}\|_\infty\le d/(1-z)$, by Lemma~\ref{lem_recovery} we have $\|(\R\circ\NN)(X_A)\|_2\ge\alpha\|X_A\|_2$ on traceless Hermitian operators. By Lemma~\ref{general_gentle_comparison_lemma}, we therefore prove (b) and (c) in~\eqref{general_three_comparisons} with the same $b$ as in (a).

\subsection{Tensorising the three comparisons}

We use Lemma~\ref{lem_tensor} for (b), which holds on positive joint operators. The outer comparisons (a) and (c) hold on the entire real space of Hermitian operators, so we can tensorise them in Hilbert--Schmidt order.

\head{Positive tests for (b)}
The intermediate quantities are centred quadratic forms on the input and receiver spaces, respectively. Write
\bb
 f_A(T)&\coloneqq(\Tr[T])^2+b\big\|T-(\Tr[T])\tau_A\big\|_2^2,\\
 f_B(Y)&\coloneqq(\Tr[Y])^2+s\big\|\R\big(Y-(\Tr[Y])\NN(\tau_A)\big)\big\|_2^2.
 \label{general_quadratic_forms}
\ee
By trace preservation and $\R(\NN(\tau_A))=\tau_A$, we also have
\bb
 f_B(Y)=(\Tr[\R(Y)])^2+s\big\|\R(Y)-(\Tr[\R(Y)])\tau_A\big\|_2^2.
 \label{general_recovered_quadratic_form}
\ee
To represent these quantities by positive tests, we use the general Haar identity.

\begin{lemma}[(Haar second moment~{\cite[Eq.~(1)]{PMM07}})]\label{general_haar_lemma}
For any operator $Z$ in dimension $d$ and a Haar-random pure state $\xi=\ketbra{\xi}$,
\bb
 \EE_\xi|\langle\xi|Z|\xi\rangle|^2
 =\frac{\|Z\|_2^2+|\Tr[Z]|^2}{d(d+1)}.
 \label{general_haar_second_moment}
\ee
\end{lemma}
For Hermitian $T$ and $0\le c\le s$, put $t\coloneqq\Tr[T]$. We apply the Haar identity to
\bb
 Z\coloneqq t\mathds{1}_A+\sqrt{cd(d+1)}(T-t\tau_A)\, .
 \label{general_haar_substitution}
\ee
Since $T-t\tau_A$ is traceless, by expanding the square we obtain
\bb
 \Tr[Z]=dt,\qquad \|Z\|_2^2=dt^2+cd(d+1)\|T-t\tau_A\|_2^2.
 \label{general_haar_substitution_moments}
\ee
We can express the random expectation as $\Tr[M_{\xi,c}T]$, where
\bb
 M_{\xi,c}\coloneqq\big(1-\sqrt{cd(d+1)}\langle\xi|\tau_A|\xi\rangle\big)\mathds{1}_A+\sqrt{cd(d+1)}\,\xi\, .
 \label{general_positive_tests}
\ee
For $0\le c\le s$, the first coefficient is nonnegative, since by~\eqref{general_recovery_input_bound} and the choice of $s$,
\bb
 \sqrt{cd(d+1)}\langle\xi|\tau_A|\xi\rangle
 &\le\sqrt{s d(d+1)}\,\frac{1+z}{d}\\
 &=1.
 \label{general_positive_tests_bound}
\ee
By~\eqref{general_haar_second_moment}, we thus obtain a positive-test representation valid for every Hermitian $T$:
\bb
 \EE_\xi\big(\Tr[M_{\xi,c}T]\big)^2
 =(\Tr[T])^2+c\big\|T-(\Tr[T])\tau_A\big\|_2^2.
 \label{general_positive_test_moment}
\ee
In (b), the positive tests act on the same joint operator $\omega_{BE}$ and are, respectively,
\bb
 VM_{\xi,b}V^\dagger,\qquad
 \R^\dagger(M_{\xi,s})\otimes \mathds{1}_E\, .
 \label{general_joint_positive_tests}
\ee
The second test is positive because $\R^\dagger$ is completely positive. By integrating identical products of these tests on two replicas, we obtain operators in the cone generated by $\sep'$ of Lemma~\ref{lem_tensor}. Although the Haar average is continuous, in finite dimension it lies in the convex hull of the compact set of identical test products, and hence has a finite convex representation. We may therefore apply that lemma to (b) for any number of channel uses within each replica, including correlated joint operators.

\head{Hilbert--Schmidt order for (a) and (c)}
For self-adjoint superoperators $\mathcal{J},\mathcal{K}$ on the real Hilbert space of Hermitian operators, $0\preceq\mathcal{J}\preceq\mathcal{K}$ implies $\mathcal{J}^{\otimes m}\preceq\mathcal{K}^{\otimes m}$ because tensor products preserve positivity. Products of elements of a Hermitian orthonormal basis span the full Hermitian space on the composite system. For a positive definite state $\sigma$, define
\bb
 \mathcal{S}_\sigma(X)\coloneqq\sigma^{-1/2}X\sigma^{-1/2},
 \label{general_sandwiched_superoperator}
\ee
so that $\Tr[X\mathcal{S}_\sigma(X)]=\widetilde Q_2(X\|\sigma)$. We denote by $\mathcal{F}_{\tau_A,c}$ the unique self-adjoint superoperator representing the quadratic form on the right of~\eqref{general_positive_test_moment}. The all-Hermitian inequalities (a) and (c) state precisely
\bb
 \text{(a)}\quad\E^\dagger\circ\mathcal{S}_{\E(\tau_A)}\circ\E&\preceq\mathcal{F}_{\tau_A,b},\\
 \text{(c)}\quad\R^\dagger\circ\mathcal{F}_{\tau_A,s}\circ\R&\preceq\mathcal{S}_{\NN(\tau_A)}.
 \label{general_outer_superoperator_order}
\ee
Since $\mathcal{S}_\sigma^{\otimes m}=\mathcal{S}_{\sigma^{\otimes m}}$, we obtain the outer comparisons at every length. By polarising~\eqref{general_positive_test_moment} and taking tensor products, we identify $\mathcal{F}_{\tau_A,c}^{\otimes m}$ with the form built from products of the one-copy Haar tests. Thus tensorised (a) and (b) agree at their common intermediate form on the compression, and (b) and (c) agree at their common form on the receiver marginal.

\begin{proof}[Proof of Theorem~\ref{th_general}]
By combining the three tensorised inequalities, we obtain~\eqref{eq_core} for every positive joint operator on the two output supports. By Lemma~\ref{lem_filter}, we therefore bound the environment relative entropy by the receiver relative entropy as in~\eqref{eq_transfer}. Substituting in~\eqref{eq_deficit} gives, for every $n$ and every input,
\bb
 \ic(\rho_{A^n},\NN^{\otimes n})\le n\ic(\NN).
 \label{general_all_inputs_bound}
\ee
The product of any one-copy maximiser attains equality because both output states are products. Hence $\ic(\NN^{\otimes n})=n\ic(\NN)$ for all $n$, and by~\eqref{eq_LSD} we obtain $Q(\NN)=\ic(\NN)$.
\end{proof}

\section{Arbitrarily many uses are required in the high-noise regime}\label{hn_high_noise_proof}

\subsection{The zero-capacity threshold and the first zero}

For a channel $\NN\colon A\to B$ we write $\NN^c$ for a complementary channel. If $\psi_{RA}$ purifies the input $\rho_A$, we set $\omega_{RB}\coloneqq(\id_R\otimes\NN)(\psi_{RA})$ and have
\bb
 \ic(\rho_A,\NN)=-H(R|B)_\omega.
 \label{hn_conditional_entropy_output}
\ee Pure inputs therefore have zero coherent information. We use data processing for mutual information and for coherent information under receiver operations~\cite{WATROUS}.

The following statement is the main step. For each block length, it exhibits a depolarising channel whose optimised coherent information vanishes on that block although its capacity is positive.

\begin{prop}\label{hn_prop_first_zero}
For every positive integer $N$, there exists a qubit depolarising channel $\D_p$ such that
\bb
\ic\big(\D_p^{\otimes N}\big)=0\qquad\text{and}\qquad Q(\D_p)>0\, .
\label{hn_eq_claim}
\ee
\end{prop}

\begin{proof}[Proof of Theorem~\ref{hn_th_main} from Proposition~\ref{hn_prop_first_zero}]
For $0\le p<q\le1/4$, we have $\D_q=\D_u\circ\D_p$ with $u=(q-p)/(1-4p/3)$. By data processing and~\eqref{eq_LSD}, for every $k\ge1$ and every input $\rho$,
\bb
 \ic(\rho,\D_q^{\otimes k})\le\ic(\rho,\D_p^{\otimes k})\, ,\qquad Q(\D_q)\le Q(\D_p)\, .
 \label{hn_eq_modulus}
\ee
For $p\ge1/4$ the capacity vanishes by antidegradability~\cite[Appendix~B.5]{Cubitt2008}.

The set of $p$ for which $Q(\D_p)>0$ is open relative to $[0,1]$. Indeed, by~\eqref{eq_LSD}, a single input on a finite number of uses witnesses positivity. Its coherent information depends continuously on $p$, since the Pauli dilation and the entropy are continuous~\cite{Audenaert2007}. Together with~\eqref{hn_eq_modulus} this gives $Q(\D_p)>0$ precisely for $0\le p<p_*$.

Let $p_N$ be a parameter as in Proposition~\ref{hn_prop_first_zero}. Then $p_N<p_*$. For $p_N\le p<p_*$, by~\eqref{hn_eq_modulus} and the fact that pure inputs attain zero, we have $\ic(\D_p^{\otimes N})=0$. Appending pure inputs leaves the coherent information unchanged, so
\bb
 0\le\ic(\D_p^{\otimes k})\le\ic(\D_p^{\otimes N})=0\qquad(1\le k\le N)\, .
\ee
\end{proof}

\subsection{Positive capacity at the first zero}\label{hn_sec_first_zero}

\begin{proof}[Proof of Proposition~\ref{hn_prop_first_zero}]
Fix $N$. We increase the noise until the optimised coherent information of $N$ uses first vanishes. We will show that \emph{at this very point} a longer block still has positive coherent information.

\head{Choosing the channel}
For a state $\rho$ on the $N$ input qubits, put
\bb
f_p(\rho)\coloneqq\ic\big(\rho,\D_p^{\otimes N}\big),\qquad
g_N(p)\coloneqq\max_\rho f_p(\rho)=\ic\big(\D_p^{\otimes N}\big)\, .
\label{hn_eq_fg}
\ee
Pure inputs give zero. At $p=0$ the receiver gets the input, and at $p=3/4$ the output is independent of it. Hence
\bb
f_0(\rho)=H(\rho),\qquad f_{3/4}(\rho)=-H(\rho),\qquad g_N(0)=N,\qquad g_N(3/4)=0\, .
\label{hn_eq_endpoints}
\ee
The Pauli dilation of $\D_p$ depends continuously on $p$, so both outputs of the block depend continuously on $(p,\rho)$. By continuity of the entropy~\cite{Audenaert2007}, $f_p(\rho)$ is jointly continuous. Maximising over a compact set preserves continuity. Hence we may take
\bb
p_N\coloneqq\min\big\{p\in[0,3/4]:\ g_N(p)=0\big\}>0\, .
\label{hn_eq_first_zero}
\ee
From now on, write $\NN=\D_{p_N}^{\otimes N}$. Choose noise parameters $s_j\uparrow p_N$ from below and a maximiser $\rho_j$ for each $s_j$. Passing to a subsequence gives
\bb
\rho_j\longrightarrow\tau,\qquad f_{s_j}(\rho_j)>0,\qquad f_{p_N}(\tau)=g_N(p_N)=0\, .
\label{hn_eq_limit}
\ee
Every pure input also attains zero. \emph{Can a sequence of inputs with positive coherent information approach a pure state?}

\head{Why the limiting input is mixed}
Put $d=2^N$. For $p_N/2\le p\le p_N$, each use replaces its input by $\mathds{1}/2$ with probability $4p/3$ and otherwise acts as the identity. All $N$ inputs are replaced with probability at least $z\coloneqq(2p_N/3)^N>0$, so for some channel $\mathcal{M}_p$,
\bb
\D_p^{\otimes N}=z\,\mathcal{R}+(1-z)\mathcal{M}_p,\qquad \mathcal{R}(X)=\Tr[X]\,\mathds{1}/d\, .
\label{hn_eq_replacement}
\ee
Consider the spectral ensemble $\rho=\sum_i\lambda_i\psi_i$ with $\lambda_1=\|\rho\|_\infty=1-t$. Its ensemble states are pure and therefore have zero coherent information, so $f_p(\rho)=\chi_B-\chi_E$, where $\chi_B$ and $\chi_E$ are the Holevo informations of the ensemble at the receiver and at the environment.

For the environment, we dilate~\eqref{hn_eq_replacement} with an orthogonal flag for the two terms. In the replacement branch the environment keeps the input. Measuring the flag and discarding the other branch is an operation on the environment alone. The $\psi_i$ are orthogonal, so in the replacement branch the environment learns the state perfectly. For the receiver, we compare each output $B_i\coloneqq\D_p^{\otimes N}(\psi_i)$ with $B_1\ge z\,\mathds{1}/d$, so $D(B_i\|B_1)\le\log(d/z)$. By data processing~\cite{WATROUS} and Donald's identity~\cite[Eqs.~(8)--(9)]{SchumacherWestmoreland2001}, we obtain
\bb
\chi_E&\ge z\,H(\rho)\ge z\,h_2(t),\\
\chi_B&\le\sum_{i\ne1}\lambda_i\,D(B_i\|B_1)\le t\log(d/z),\\
f_p(\rho)&\le t\log(d/z)-z\,h_2(t)<0
\label{hn_eq_near_pure}
\ee
for all sufficiently small $t>0$, uniformly in $p$, since $h_2(t)/t\to\infty$ as $t\to0^+$. The inputs $\rho_j$ in~\eqref{hn_eq_limit} have positive coherent information, so their largest eigenvalues stay bounded away from one. Thus the limit $\tau$ is mixed.

\head{A private signal}
The mixed maximiser $\tau$ gives us two resources. The first is a private signal. Following Watanabe~\cite[proof of Proposition~2]{Watanabe2012}, we choose a mixed state $\rho_0$ in the support of $\tau$ so close to pure that $f_{p_N}(\rho_0)<0$ by~\eqref{hn_eq_near_pure}. Since $\tau$ is full rank on its support, for small enough $\pi_0>0$ we can write
\bb
\pi_1=1-\pi_0,\qquad \rho_1=\frac{\tau-\pi_0\rho_0}{\pi_1}\ge0,\qquad \tau=\pi_0\rho_0+\pi_1\rho_1\, .
\label{hn_eq_ensemble}
\ee
Let $X$ be the classical register recording the index $x$, and let $\rho_{x,BE}=V\rho_{x,A}V^\dagger$ for a Stinespring isometry $V$ of $\NN$. Expanding the two Holevo informations gives
\bb
\Delta&\coloneqq I(X:B)-I(X:E)=H(X|E)-H(X|B)\\
&=\big[H(B)-H(E)\big]-\sum_x \pi_x\big[H(B)_{\rho_x}-H(E)_{\rho_x}\big]\\
&=f_{p_N}(\tau)-\pi_0f_{p_N}(\rho_0)-\pi_1f_{p_N}(\rho_1)>0\, .
\label{hn_eq_private}
\ee
Indeed, the average input attains zero coherent information, and $\rho_0$ and $\rho_1$ have strictly negative and nonpositive coherent information, respectively.

\head{A code with entanglement fidelity close to one half}
The second resource comes from the fluctuations of the coherent information. Its mean is zero, yet its variance is positive. Let $\psi_{SA}$ purify $\tau$ with $|S|=\rk\tau$ and put $\eta_{SB}=(\id_S\otimes\NN)(\psi_{SA})$. Write
\bb
L&=\log\eta_{SB}-\log(\mathds{1}_S\otimes\eta_B),\\
\mu&=\Tr[\eta_{SB}L]=f_{p_N}(\tau)=0,\qquad v=\Tr\big[\eta_{SB}(L-\mu\mathds{1})^2\big]\, .
\label{hn_eq_variance}
\ee
By~\eqref{hn_eq_replacement}, $\eta_{SB}\ge z\,\psi_S\otimes\mathds{1}/d>0$. Thus $v=0$ would imply
\bb
L=0\quad\Longrightarrow\quad \eta_{SB}=\mathds{1}_S\otimes\eta_B\quad\Longrightarrow\quad 1=|S|,
\label{hn_eq_variance_positive}
\ee
where the last step takes traces. This is impossible since $\tau$ is mixed.

Fix $0<\gamma<1/2$ and set $\eps=1/2+\gamma$. The second-order achievability bound of Beigi, Datta and Leditzky~\cite[arXiv v4, Definition~2.8 and Theorem~3.5]{BeigiDattaLeditzky2016} gives a transmission code on $m$ uses of $\NN$ with isometric encoder, message dimension $M$ and entanglement fidelity $F_{\mathrm{e}}$ satisfying
\bb
F_{\mathrm{e}}\ge\frac12-\gamma,\qquad
\log M\ge m\mu+\sqrt{mv}\,\Phi^{-1}\big(\tfrac12+\gamma\big)-O(\log m)\, .
\label{hn_eq_second_order}
\ee
Here $F_{\mathrm e}$ is the overlap with the maximally entangled target, and $\Phi$ is the standard normal distribution function. For $\eps>1/2$ the bound uses the largest variance among maximisers, so we may use $v$. The first term vanishes, while $\Phi^{-1}(1/2+\gamma)>0$. Thus we can make $M$ arbitrarily large while keeping $F_{\mathrm e}\ge1/2-\gamma$.

\head{Transmitting the purification}
Following Smith and Yard~\cite[Supplement, Eqs.~(S1)--(S4)]{superactivation}, we purify $\rho_{XA}=\sum_x \pi_x\ketbra{x}_X\otimes\rho_{x,A}$ by a register $F$ of dimension at most $2d$. Relabel $X$ as the reference $R$. Applying the channel isometry to $A$ gives a pure state on $RBEF$. If the receiver gets $F$ or discards it, the respective coherent informations are
\bb
-H(R|BF)&=H(R|E)=H(X|E),\\
-H(R|B)&=-H(X|B)\, .
\label{hn_eq_two_branches}
\ee
A half-erasure channel would give their average, $\Delta/2>0$, and reveal which event occurred. \emph{How much do we lose if the receiver cannot tell whether transmission succeeded?}

\head{One bit for the entire block}
Take $n$ copies of the purification. Send $A^n$ through $\NN^{\otimes n}$ and embed \emph{all of $F^n$ in a single code} from~\eqref{hn_eq_second_order} with $M\ge(2d)^n$. Let $\mathcal{L}$ be the resulting channel on dimension $M$, including encoding and decoding. Any output of the decoder outside the code space can be mapped back into it without decreasing $F_{\mathrm{e}}$.

Conjugate the code input by a uniformly random Weyl operator and undo it at the output. The twirl of D\"ur, Hein, Cirac and Briegel~\cite[Eqs.~(36)--(42)]{Dur2005} gives, with $W_0=\mathds{1}$,
\bb
\overline{\mathcal{L}}(\rho)=\frac1{M^2}\sum_u W_u^\dagger\,\mathcal{L}\big(W_u\rho W_u^\dagger\big)W_u=\sum_w q_wW_w\rho W_w^\dagger,\qquad q_0=F_{\mathrm{e}}\, .
\label{hn_eq_twirl}
\ee
Indeed, the twirl preserves the overlap with the maximally entangled target. Distinct Weyl errors on one half give orthogonal states, so $F_{\mathrm{e}}=\sum_wq_w\big|\Tr[W_w]/M\big|^2=q_0$.

Imagine giving the receiver a bit $C$ recording whether $w=0$ in~\eqref{hn_eq_twirl}. With no error the receiver gets $F^n$ intact. On error the receiver can discard the code output $\widehat F$, which preserves the marginal on $R^nB^n$. With $Y=B^n\widehat F$, data processing and~\eqref{hn_eq_two_branches} give
\bb
-H(R^n|YC)&\ge n\big[F_{\mathrm{e}}H(X|E)-(1-F_{\mathrm{e}})H(X|B)\big]\\
&\ge n\Delta/2-n\gamma\big[H(X|E)+H(X|B)\big]\\
&\ge n\Delta/2-2n\gamma\, .
\label{hn_eq_with_flag}
\ee
Here we used that $X$ is a classical bit, so $0\le H(X|B)\le1$ and $0\le H(X|E)\le1$. Forgetting $C$ therefore costs at most one bit for the entire block. Indeed,
\bb
I(R^n:C|Y)&=H(C|Y)-H(C|R^nY)\le H(C)\le1\, .
\ee
Hence
\bb
-H(R^n|Y)&=-H(R^n|YC)-I(R^n:C|Y)\\
&\ge n\Delta/2-2n\gamma-1\, .
\label{hn_eq_one_bit}
\ee

\head{Fixing the code}
Let $\omega^u$ denote the output for conjugation $u$ and $\bar\omega$ its average. Discarding a classical record of $u$ cannot decrease the conditional entropy, so $H(R^n|Y)_{\bar\omega}$ is at least the average of $H(R^n|Y)_{\omega^u}$ over $u$. For each fixed $u$, we absorb the isometric encoder into the input and drop the decoder, which by data processing~\cite{WATROUS} can only increase the coherent information. Hence
\bb
\ic\big(\NN^{\otimes(n+m)}\big)\ \ge\ \max_u\big[-H(R^n|Y)_{\omega^u}\big]\ \ge\ -H(R^n|Y)_{\bar\omega}\, .
\label{hn_eq_derandomise}
\ee
Fix $\gamma=\Delta/8$ and $n>4/\Delta$. Now choose $m$ so that~\eqref{hn_eq_second_order} gives $M\ge(2d)^n$. By~\eqref{eq_LSD},~\eqref{hn_eq_derandomise} and~\eqref{hn_eq_one_bit},
\bb
Q(\D_{p_N})\ \ge\ \frac{\ic\big(\NN^{\otimes(n+m)}\big)}{N(n+m)}\ \ge\ \frac{n\Delta/4-1}{N(n+m)}>0\, .
\label{hn_eq_capacity_positive}
\ee
By~\eqref{hn_eq_first_zero}, $\ic(\D_{p_N}^{\otimes N})=0$. Thus the channel at the first zero of $g_N$ has the required properties.
\end{proof}

\section{Private capacity at low noise}\label{sec_private}

\begin{proof}[Proof of Proposition~\ref{prop_private_blocks}]
Fix $N$ and let $p\to0^+$. By Theorem~\ref{th_dep}, we have $Q(\D_p)=\ic(\D_p)$ for $p\le0.0444$. We will use the complementary channel $\E_p$ to compare private information at different block lengths. Put
\bb
 J_k(p)\coloneqq\frac1k\,\ic\big(\E_p^{\otimes k}\big)\, .
 \label{pb_eq_J}
\ee
Write $q=(1-p,p/3,p/3,p/3)$ and $q_s=\prod_iq_{s_i}$ for the probability of the Pauli string $P_s$. For the dilation $V$ in~\eqref{pauli_dilation}, we have
\bb
 V^{\otimes k}\ket{u}=\sum_s\sqrt{q_s}\,P_s\ket{u}\otimes\ket{s}\, .
 \label{pb_eq_dilation}
\ee
Thus a Pauli string at the input acts by the same string on $B^k$ and by a diagonal sign matrix on $E^k$. We claim that
\bb
 0\le J_k(p)=\frac1k\,P^{(1)}\big(\D_p^{\otimes k}\big)-Q(\D_p)\le P(\D_p)-Q(\D_p)\, .
 \label{pb_eq_gap}
\ee
Indeed, $J_k(p)\ge0$ by considering pure inputs. Since complementary coherent informations have opposite signs, we can bound~\eqref{eq_private} on $k$ uses by $k[Q(\D_p)+J_k(p)]$. To attain this bound, we conjugate a maximiser for $\E_p^{\otimes k}$ by a uniformly random Pauli string. By~\eqref{pb_eq_dilation}, each ensemble member still attains $kJ_k(p)$ for the complement, while the average $\pi_{A^k}$ attains $kQ(\D_p)$ by Theorem~\ref{th_dep}.

Taking the supremum over $k$ and using~\eqref{private_capacity_formula}, we obtain the last inequality in~\eqref{pb_eq_gap} and $P(\D_p)-Q(\D_p)=Q(\E_p)$. In fact, for any qubit Pauli channel $\NN_q$ with Pauli probabilities $q$ and $Q(\NN_q)=1-H(q)$, the maximally mixed input is optimal on every block. By averaging over Pauli strings as above, we thus obtain equality in the bound of Hirche and Leditzky~\cite[Corollary~2.4]{HL},
\bb
 P(\NN_q)-Q(\NN_q)=Q(\NN_q^c)\, .
 \label{pauli_gap}
\ee
In particular, $P(\NN_q)>Q(\NN_q)$ whenever at least three entries of $q$ are positive, since then $\ic(\NN_q^c)>0$ by Leung and Watrous~\cite[Theorem~2]{LW}.

To prove Proposition~\ref{prop_private_blocks}, it now suffices to find $m>N$ with $J_m(p)>J_k(p)$ for all $1\le k\le N$. We first bound $J_N(p)$ from above, then construct a longer block.

\head{What the environment can learn}
Put $L=\log(1/p)$. Take a spectral ensemble $\rho=\sum_i\lambda_i\ketbra{u_i}$ on $N$ inputs with $\lambda_1=\|\rho\|_\infty=1-t$. Write $\chi_B$ and $\chi_E$ for the Holevo informations of this ensemble at the receiver and at the environment. Its ensemble states are pure, so $\ic(\rho,\E_p^{\otimes N})=\chi_E-\chi_B$ is a difference of Holevo informations. We need only consider positive values. Since $B$ receives a mixture of unitary conjugates of $\rho$ and $E$ has diagonal $q^{\otimes N}$,
\bb
t\le-\log(1-t)\le H(\rho)\le H(B)<H(E)\le NH(q)=O_N(pL)\, .
\label{pb_eq_small_t}
\ee

For each $i$, rotate $B$ in $V^{\otimes N}\ket{u_i}$ so that the component on the no-error label is the same for all $i$. The resulting purifications $\ket{w_i}$ of the environment outputs share this component of squared norm $(1-p)^N$. Thus, with $\omega=\sum_i\lambda_i\ketbra{w_i}$,
\bb
|\langle w_1|w_i\rangle|\ge2(1-p)^N-1\ge1-2Np\, ,\qquad \bra{w_1}\omega\ket{w_1}\ge1-4Npt\, .
\label{pb_eq_overlap}
\ee
Discarding $B$ cannot increase the Holevo information~\cite{WATROUS}. The largest eigenvalue of $\omega$ is at least $1-4Npt$, and the remaining weight is spread over at most $2^N-1$ eigenvalues. Using $h_2(x)\le x\log(\mathrm{e}/x)$ gives
\bb
\chi_E&\le H(\omega)\\
&\le h_2(4Npt)+4N^2pt\\
&\le4Npt\log(1/t)+O_N(ptL)\, .
\label{pb_eq_env_upper}
\ee

\head{What the receiver can learn}
Test whether the output is orthogonal to $\ket{u_1}$. The test succeeds with probability $b\le t+Np$ on average and $b_i\ge1-Np$ on each state $u_i$ with $i\ne1$, since the probability of any error is at most $Np$. By data processing, with $D_{\mathrm{bin}}$ denoting the binary relative entropy,
\bb
\chi_B&\ge\sum_{i\ne1}\lambda_iD_{\mathrm{bin}}(b_i\|b)\\
&\ge t\left[(1-Np)\log\frac1{t+Np}-1\right]\\
&\ge(1-o(1))\,tL\, .
\label{pb_eq_rec_lower}
\ee
Here $D_{\mathrm{bin}}(x\|y)\ge x\log(1/y)-h_2(x)$, and $t+Np=O_N(pL)$ by~\eqref{pb_eq_small_t}. The last bound is therefore uniform in $\rho$. Subtracting~\eqref{pb_eq_rec_lower} from~\eqref{pb_eq_env_upper} gives, for sufficiently small $p$,
\bb
NJ_N(p)&\le\max_{t>0}\,t\big[4Np\log(1/t)-L/2\big]\\
&=\frac{4Np}{\mathrm{e}\ln2}\,p^{1/(8Np)}\, .
\label{pb_eq_short}
\ee

\head{Two states for a longer block}
We want the environment to identify a rare state $\xi$ with probability of order $np$ and never mistake $\psi$ for $\xi$. At the same time, a superposition of single-qubit errors should take $\psi$ to $\xi$. \emph{How can we arrange both?}

Take $n=512N$ and $m=2n+1$. Label the $m$ inputs by $0,1,\ldots,2n$, and for an operator $O$ on one qubit write $O_l$ for $O$ acting on input $l$. Put
\bb
S=\ketbraa{0}{1}=(X+iY)/2\, ,\qquad R=\ketbra{1}=(\mathds{1}-Z)/2\, ,\qquad T=S+R/n\, .
\label{pb_eq_STR}
\ee
The eigenvectors $\ket{0}$ and $\ket{\phi}=\ket{0}+\ket{1}/n$ of $T$ have eigenvalues $0$ and $1/n$. Expand $\ket{+}^{\otimes n}$ in this basis using $\sqrt2\ket{+}=(1-n)\ket{0}+n\ket{\phi}$. Collecting the terms with $j$ copies of $\ket{\phi}$ into $\ket{v_j}$ gives, on the inputs $n+1,\ldots,2n$,
\bb
\sum_{j=0}^n\ket{v_j}=\ket{+}^{\otimes n}\, ,\qquad\left(\sum_{l=n+1}^{2n}T_l\right)\ket{v_j}=\frac jn\ket{v_j}\, .
\label{pb_eq_vj}
\ee
On the inputs $0,\ldots,n$ let $\ket{e_j}$ have a single one at input $j$ and let $\ket{\mathbf{0}}$ be the all-zero string. With $C^2=\sum_{j=0}^n\|v_j\|^2$, our two states are
\bb
\ket{\psi}=C^{-1}\sum_{j=0}^n\ket{e_j}\ket{v_j}\, ,\qquad\ket{\xi}=\ket{\mathbf{0}}\ket{+}^{\otimes n}\, .
\label{pb_eq_letters}
\ee
Consider the two operators
\bb
F=\sum_{l=n+1}^{2n}T_l-\sum_{j=0}^n\frac jnR_j\, ,\qquad K=\sum_{j=0}^nS_j\, .
\label{pb_eq_FK}
\ee
On each term of $\ket{\psi}$ the two sums in $F$ cancel. Applying $K$ instead removes the record of $j$ and adds the vectors $\ket{v_j}$ coherently. Thus
\bb
F\ket{\psi}=0\, ,\qquad\|F\ket{\xi}\|\ge|\bra{\xi}F\ket{\xi}|=(n+1)/2\, ,\qquad K\ket{\psi}=C^{-1}\ket{\xi}\, .
\label{pb_eq_FK_action}
\ee

\head{Measuring a superposition of errors}
For $G=\sum_sg_sP_s\ne0$, put $\zeta_G=\sum_s|g_s|^2/q_s$. By projecting the environment onto the unit vector
\bb
\ket{f_G}=\frac1{\sqrt{\zeta_G}}\sum_s\frac{\overline{g_s}}{\sqrt{q_s}}\ket{s}\, ,
\ee
we can implement $G$ up to a scalar. Indeed, by~\eqref{pb_eq_dilation},
\bb
(\mathds{1}\otimes\bra{f_G})V^{\otimes m}=G/\sqrt{\zeta_G}\, .
\label{pb_eq_fG}
\ee
Thus the outcome has probability $\|G\ket{u}\|^2/\zeta_G$ on $\ket{u}$ and contributes $G\ketbra{u}G^\dagger/\zeta_G$ to the receiver's output. In~\eqref{pb_eq_FK} only the identity and single-qubit errors occur. Each Pauli string of weight one has probability $(p/3)(1-p)^{m-1}$. The identity contributes nothing to the limit of $p\,\zeta_G$. Summing the squared Pauli coefficients in~\eqref{pb_eq_STR} and~\eqref{pb_eq_FK} gives
\bb
\lim_{p\to0^+}p\,\zeta_F=3\left[\frac n2+\frac{n+\sum_{j=0}^nj^2}{4n^2}\right]\le3n\, ,\qquad\lim_{p\to0^+}p\,\zeta_K=\frac{3(n+1)}2\, .
\label{pb_eq_zeta}
\ee

\head{Recognising the rare state}
Write $\psi$ and $\xi$ for the pure states in~\eqref{pb_eq_letters} and give them probabilities $1-t$ and $t$. By~\eqref{pb_eq_FK_action} and~\eqref{pb_eq_zeta}, the outcome $f_F$ is impossible on $\psi$ and occurs on $\xi$ with probability at least $(n/2)^2/(4n/p)=np/16$ for small $p$. Given this outcome the posterior assigns probability one to $\xi$, so its relative entropy from the prior is $\log(1/t)$. Keeping only this outcome in the mutual information gives
\bb
\chi_E\ge t\,\frac{np}{16}\log(1/t)\, .
\label{pb_eq_env_lower}
\ee

\head{The cost at the receiver}
Write $\beta_\psi=\D_p^{\otimes m}(\psi)$ and similarly for $\xi$. Now take $G=K$ in~\eqref{pb_eq_fG}. By~\eqref{pb_eq_FK_action}, the outcome $f_K$ contributes $\xi/(C^2\zeta_K)$ to $\beta_\psi$. Since $C$ is fixed as $p\to0$, this is at least $c_np\,\xi$ for some $c_n>0$ by~\eqref{pb_eq_zeta}. Also, each use replaces its input by $\mathds{1}/2$ with probability $4p/3$. Replacing all $m$ inputs gives the second of the bounds
\bb
\beta_\psi\ge c_np\,\xi\, ,\qquad\beta_\psi\ge(2p/3)^m\mathds{1}\, .
\label{pb_eq_rec_bounds}
\ee
With probability $(1-p)^m$ the receiver gets $\xi$ unchanged. Write $\beta_\xi=(1-p)^m\xi+[1-(1-p)^m]\omega'$ for a state $\omega'$. By operator monotonicity of the logarithm, $\sigma\ge a\rho$ with $a>0$ implies $D(\rho\|\sigma)\le\log(1/a)$. Apply the first bound in~\eqref{pb_eq_rec_bounds} to $\xi$ and the second to $\omega'$. By convexity of relative entropy,
\bb
\chi_B&\le t\,D(\beta_\xi\|\beta_\psi)\\
&\le t\left[\log\frac1{c_np}+mp\cdot m\log\frac3{2p}\right]\\
&\le\frac32\,tL\, ,
\label{pb_eq_rec_upper}
\ee
for sufficiently small $p$. The first inequality follows by expanding $t\,D(\beta_\xi\|\beta_\psi)-\chi_B=D((1-t)\beta_\psi+t\beta_\xi\|\beta_\psi)\ge0$. The last uses $\log(1/(c_np))=L+O_n(1)$ and $m^2p\log(3/(2p))=o(1)$.

\head{Comparing the two blocks}
Take $t=p^{32/(np)}$. Both states are pure, so~\eqref{pb_eq_env_lower} and~\eqref{pb_eq_rec_upper} give
\bb
mJ_m(p)&\ge\ic\big((1-t)\psi+t\xi,\E_p^{\otimes m}\big)\\
&=\chi_E-\chi_B\\
&\ge 2tL-\tfrac32\,tL\\
&=\tfrac12\,tL\, .
\label{pb_eq_long}
\ee
Since $m$ is fixed, for sufficiently small $p$ we have $J_m(p)\ge t=p^{1/(16Np)}$. In particular $P(\D_p)-Q(\D_p)\ge J_m(p)>0$ by~\eqref{pb_eq_gap}. For each $1\le k\le N$, by applying~\eqref{pb_eq_short} with $k$ in place of $N$ we obtain
\bb
 0\le\frac{P^{(1)}\big(\D_p^{\otimes k}\big)/k-Q(\D_p)}{P(\D_p)-Q(\D_p)}
 &\le\frac{J_k(p)}{J_m(p)}\\
 &\le\frac{4p}{\mathrm e\ln2}\,p^{1/(8kp)-1/(16Np)}\\
 &\le\frac{4p}{\mathrm e\ln2}\,p^{1/(16Np)}
 \xrightarrow[p\to0^+]{}0\, .
 \label{pb_eq_fraction}
\ee
There are only finitely many $k\le N$, so we can make this fraction strictly less than one for all of them simultaneously.
\end{proof}

\section{Strict superadditivity with an amplitude damping channel}\label{sec_jointproof}

We now prove~\eqref{fixed_partner_gain}. We use the Pauli form of the first channel and the fact that its maximally mixed input attains the quantum capacity. For the depolarising channel we proved the capacity formula in Theorem~\ref{th_dep}. In Appendix~\ref{app_weights} we verify it for two larger families of Pauli channels.

Smith and Yard \cite{superactivation} used a symmetric channel to convert private communication into quantum communication. We give a two-qubit example using the entropy of an eigenvalue emerging from zero, a mechanism studied by Siddhu \cite{Sid} and Singh and Datta \cite{singh2022detecting}, and used for example in \cite{LLSSS}.

Let $\A_\gamma$ be the qubit amplitude damping channel with damping probability $\gamma\in[0,1]$. We choose the Stinespring isometry $V\colon A\to B\otimes E$ given by
\bb
 V\ket{0}_A&=\ket{00}_{BE}\, ,\\
 V\ket{1}_A&=\sqrt{1-\gamma}\ket{10}_{BE}+\sqrt{\gamma}\ket{01}_{BE}\, .
\ee
By tracing out $B$, we obtain the complementary channel $\A_{1-\gamma}$. For $\gamma\ge1/2$, the environment can simulate the receiver. Indeed, by composing two amplitude damping channels we obtain
\bb
 \A_{\frac{2\gamma-1}{\gamma}}\circ\A_{1-\gamma}=\A_\gamma\, .
 \label{ad_simulation}
\ee
Thus $\A_\gamma$ is antidegradable and has zero quantum and private capacities, $Q(\A_\gamma)=P(\A_\gamma)=0$.

For a probability distribution $q=(q_0,q_1,q_2,q_3)$ let
\bb
 \NN_q(\rho)=q_0\rho+q_1X\rho X+q_2Y\rho Y+q_3Z\rho Z\, .
 \label{asymmetric_pauli_channel}
\ee

\begin{manualprop}{\ref{th_joint}}[(General Pauli case)]
Let $\NN_q$ be a qubit Pauli channel with $Q(\NN_q)=1-H(q)$, and $\A_\gamma$ the qubit amplitude damping channel with damping probability $\gamma$. If all four Pauli probabilities are positive, then for every $1/2\le\gamma<1$,
\bb
 \ic(\NN_q\otimes\A_\gamma)>Q(\NN_q)+Q(\A_\gamma)\, .
 \label{eq_super}
\ee
If exactly three probabilities are positive, choose input and output bases so that $q_2=0$. Then~\eqref{eq_super} holds for $1/2\le\gamma<4(1-q_1)/(5-4q_1)$. In both cases a separable input of rank two suffices.
\end{manualprop}

In particular, by taking $q=(1-p,p/3,p/3,p/3)$ and $\gamma=1/2$, we obtain~\eqref{fixed_partner_gain} for every $0<p\le0.0444$. More generally, the hypothesis $Q(\NN_q)=1-H(q)$ holds throughout the two regions in~\eqref{pauli_regions}.

\begin{proof}
We encode a uniform bit in the first qubit and record its sign in a small amplitude of the second. For $0<t<1$, we set
\bb
\omega_t=\tfrac12\sum_{j=0}^1\ketbra{j}\ot\ketbra{u_j(t)},\qquad
\ket{u_j(t)}=\sqrt{1-t}\ket0+(-1)^j\sqrt t\ket1\, .
\ee
The two product vectors are orthogonal because of the first register. The sign of the small amplitude will increase the receiver entropy by order $t\log(1/t)$. With all four errors present, the environment entropy changes by only $O(t)$. At $t=0$ the first input is $\pi_A$ and the second is fixed, so the coherent information is $Q(\NN_q)$. We compare the changes in the two output entropies as $t\to0^+$. For damping probability $\lambda$, the second qubit conditional on the input bit $j$ has output state
\bb
 R_j(\lambda)\coloneqq\A_\lambda\big(\ketbra{u_j(t)}\big)
 =
 \begin{pmatrix}
 1-(1-\lambda)t&(-1)^j\sqrt{(1-\lambda)t(1-t)}\\
 (-1)^j\sqrt{(1-\lambda)t(1-t)}&(1-\lambda)t
 \end{pmatrix}\, .
\ee

\paragraph{Receiver.} The first bit is flipped with probability $r=q_1+q_2$ and remains uniform. Given the received bit $j$, the other qubit has state $(1-r)R_j(\gamma)+rR_{1-j}(\gamma)$. Its determinant is
\bb
(1-\gamma)t\big[1-(1-\gamma)t-(1-2r)^2(1-t)\big]
=4(1-\gamma)r(1-r)t+O(t^2)\, .
\ee
A trace-one qubit state of determinant $d$ has smaller eigenvalue $(1-\sqrt{1-4d})/2=d+O(d^2)$. Since $h_2(u)=u\log(1/u)+O(u)$, the joint receiver entropy is
\bb
1+4(1-\gamma)r(1-r)t\log(1/t)+O(t)\, .
\label{eq:receiver-entropy}
\ee

\paragraph{Environment.} We use~\eqref{pauli_dilation} with probabilities $q_i$ and denote its complementary channel by $\E$. We put $x=\gamma t$ and $D=\E(Z)/2$. Since $\E(\ketbra{j})=\gamma_q+(-1)^jD$, by averaging over the sent bit we obtain the matrix
\bb
\tfrac12\sum_j \E(\ketbra{j})\ot R_j(1-\gamma)
=
\begin{pmatrix}
(1-x)\gamma_q&\sqrt{x(1-t)}D\\
\sqrt{x(1-t)}D&x\gamma_q
\end{pmatrix}
\ee
in the record basis. We add Pauli labels by multiplying the corresponding matrices modulo phases, so that $1+3=2$, $2+3=1$ and $3+3=0$. The only nonzero entries allowed in row $i$ of $D$ are at $i+3$, with magnitude $\sqrt{q_i q_{i+3}}$, since $\Tr[P_lP_iZ]/2$ vanishes unless $l=i+3$. Including zero rows for absent labels, the state therefore splits into four two-by-two blocks, pairing $\ket{i,0}$ with $\ket{i+3,1}$. Their traces and determinants are
\bb
(1-x)q_i+xq_{i+3},\qquad
x(t-x)q_iq_{i+3}=\gamma(1-\gamma)t^2 q_iq_{i+3}\, .
\ee
If $q_i>0$, one eigenvalue is $q_i+O(t)$ and the other is $O(t^2)$. Their total entropy contribution is $-q_i\log q_i+O(t)$. If $q_i=0$, the eigenvalues are $0$ and $xq_{i+3}$. Consequently the joint environment entropy is
\bb
H(q)+\gamma t\log(1/t)\sum_{i:q_i=0}q_{i+3}+O(t)\, .
\label{eq:environment-entropy}
\ee

\paragraph{The gain.} By subtracting the environment entropy \eqref{eq:environment-entropy} from the receiver entropy \eqref{eq:receiver-entropy}, we obtain the coefficient of $t\log(1/t)$ in the coherent information. If all four Pauli probabilities are positive, this coefficient is $4(1-\gamma)r(1-r)>0$ for $1/2\le\gamma<1$. If only $q_2$ vanishes, we obtain
\bb
 4(1-\gamma)q_1(1-q_1)-\gamma q_1
 =q_1\big[4(1-q_1)-(5-4q_1)\gamma\big]\, .
 \label{ad_three_weights}
\ee
For $\gamma\ge1/2$ this is positive precisely when $\gamma<4(1-q_1)/(5-4q_1)$. In either case the positive term of order $t\log(1/t)$ dominates the $O(t)$ remainder for sufficiently small $t>0$, proving~\eqref{eq_super}.
\end{proof}

\section{Acknowledgements}
S.B.~and F.L.~are supported by the National Science Foundation grant No.~2426103.
L.L.\ acknowledges financial support from the European Union (ERC StG ETQO, Grant Agreement no.\ 101165230). M.T.~is supported by the Singapore NRF Investigatorship award (NRF-NRFI10-2024-0006).

\bibliography{biblio}

\appendix
\section{The two Pauli noise regimes for strict superadditivity}\label{app_weights}

Here we justify the two sufficient conditions on $q$ used in Section~\ref{sec_jointproof}. For the channel in~\eqref{asymmetric_pauli_channel}, suppose that
\bb
 \begin{gathered}
 q_1+q_2+q_3\le0.0444\\
 \text{or}\\
 0\le q_3<1/2\qquad\text{and}\qquad q_1+q_2\le(1-2q_3)^8/1100\, .
 \end{gathered}
 \label{pauli_regions}
\ee
We will prove that in either case
\bb
 \frac1n\ic\big(\NN_q^{\otimes n}\big)=Q(\NN_q)=1-H(q)\qquad(n\ge1)\, .
 \label{asymmetric_capacity_formula}
\ee
The first condition allows any allocation of the total error among the three axes. The second permits transverse noise near each dephasing channel with $q_3<1/2$.

\subsection{The one-qubit comparison for unequal Pauli probabilities}

Write $P_0=\mathds{1}$, $P_1=X$, $P_2=Y$, $P_3=Z$. We use the Pauli channel $\NN_q(T)=\sum_{i=0}^3q_iP_iTP_i$, its dilation and complementary reference
\bb
V\ket{\psi}\coloneqq\sum_{i=0}^3\sqrt{q_i}\,P_i\ket{\psi}\otimes\ket{i}_E,\qquad
\gamma_q\coloneqq\sum_{i=0}^3q_i\ketbra{i}_E\, .
\label{asymmetric_pauli_dilation}
\ee
As before, $\E(T)=\Tr_B[VTV^\dagger]$, and inverse powers of $\gamma_q$ act only on its support. For a nonnegative triple $\boldsymbol{c}=(c_1,c_2,c_3)$, put $c_0=1$ and define, on Hermitian operators $T$ on $m$ qubits,
\bb
F_{\boldsymbol{c}}(T)\coloneqq\sum_{u\in\{0,1,2,3\}^m}\Big(\prodno_{\ell=1}^m c_{u_\ell}\Big)\big|\Tr[P_uT]\big|^2\, .
\label{pauli_vector_quadratic_definition}
\ee
For equal weights we recover the scalar form used in the depolarising proof,
\bb
F_{(c,c,c)}(T)=F_c(T)\, .
\label{pauli_scalar_vector_agreement}
\ee
Below, $a,b,t$ denote triples, whereas a scalar subscript such as $1$ has the meaning in~\eqref{pauli_scalar_vector_agreement}.

For general Pauli probabilities $q$, we use the weights
\bb
a_i \coloneqq \sum_v\sqrt{q_vq_{v+i}} = 2\sqrt{q_0q_i} + 2\sqrt{q_jq_l}\, ,
\label{pauli_weight_definition}
\ee
where $\{i,j,l\}=\{1,2,3\}$ and addition of Pauli labels means multiplication modulo phase. By the entry calculation used in~\eqref{depolarising_one_use_expansion}, with $a=(a_1,a_2,a_3)$ we obtain for every Hermitian $T$ on $m$ qubits
\bb
\Rel{\widetilde{Q}_2}{\E^{\otimes m}(T)}{\gamma_q^{\otimes m}} = F_a(T)\, .
\label{eq_pauliweights}
\ee
For a single-qubit Hermitian $T$, when $\sum_{i=1}^3c_i\le1$ we have the positive-test representation
\bb
F_c(T) = \left(1 - \sum_{i=1}^3c_i\right)(\Tr[T])^2 + 2\sum_{i=1}^3c_i\sum_{\pm}\big(\Tr[P_{i,\pm}T]\big)^2\, .
\label{eq_frame}
\ee
Here $P_{i,\pm}=(\mathds{1}\pm P_i)/2$. Thus, for nonnegative triples $b,t$ each of sum at most one, suppose that every positive joint operator $\omega_{BE}$ on the output space of the above dilation satisfies
\bb
F_b\big(V^\dagger\omega_{BE}V\big) \le F_t\big(\Tr_E[\omega_{BE}]\big)\, .
\label{eq_paulilocal}
\ee
By applying Lemma~\ref{lem_tensor} to the tests in~\eqref{eq_frame}, as in the proof of~\eqref{depolarising_tensorised_comparison}, we obtain
\bb
F_b\big((V^{\otimes m})^\dagger\omega_{B^mE^m}V^{\otimes m}\big) \le F_t\big(\Tr_{E^m}[\omega_{B^mE^m}]\big)\, .
\label{eq_chain}
\ee
If $b_i\ge a_i$, then for the compression $\nu_{A^m}=(V^{\otimes m})^\dagger\omega_{B^mE^m}V^{\otimes m}$ and marginal $\omega_{B^m}=\Tr_{E^m}[\omega_{B^mE^m}]$ of a positive joint operator of trace at most one, we obtain
\begin{align}
&\Rel{\widetilde{Q}_2}{\E^{\otimes m}(\nu_{A^m})}{\gamma_q^{\otimes m}}\nonumber\\
&\quad=F_a(\nu_{A^m})\nonumber\\
&\quad\le F_b(\nu_{A^m})\nonumber\\
&\quad\le F_t(\omega_{B^m})\label{eq_three}\\
&\quad\le F_1(\omega_{B^m})\nonumber\\
&\quad=2^m\Tr\big[\omega_{B^m}^2\big]\nonumber\\
&\quad\le2^m\|\omega_{B^m}\|_\infty\, .\nonumber
\end{align}
For the first and third inequalities, we compare the weights of the squared Pauli coefficients, using $b_i\ge a_i$ and $t_i\le1$, respectively. For the last two steps, we use Pauli orthogonality and $\Tr[\omega_{B^m}]\le1$. By Lemma~\ref{lem_filter} with $\sigma_B=\pi_B$, $\sigma_E=\gamma_q$, we obtain for every input on $n$ qubits
\bb
 nH(q)-H(E^n)_\rho\le n-H(B^n)_\rho\, .
\label{eq_contraction}
\ee

Indeed, the diagonal of the environment output is $q^{\otimes n}$, so the identities in~\eqref{eq_loss} hold with these probabilities. Rearranging~\eqref{eq_contraction} gives the desired upper bound on coherent information. The maximally mixed input attains it, proving~\eqref{asymmetric_capacity_formula} once we have constructed the two sets of weights.

\subsection{A bound in terms of the total error probability}

We first distribute the available receiver weights among the three axes so that the same total error threshold applies to asymmetric Pauli noise.
\begin{lemma}\label{lem_asym}
Let $q=(q_0,q_1,q_2,q_3)$ be a probability distribution with $p=1-q_0\le0.0444$, and let $a_i$ be the complementary weights in~\eqref{pauli_weight_definition}. There are triples $b,t$ with $b_i>a_i$, $0<t_i<0.55$, $\sum_i b_i\le1$ and $\sum_i t_i=1$ such that, for the dilation~\eqref{asymmetric_pauli_dilation}, \eqref{eq_paulilocal} holds for every $\omega_{BE}\ge0$.
\end{lemma}
\begin{proof}
At $p=0$, we have $a_i=0$ and may take $b_i=t_i=1/3$: the compression is bounded above by the receiver marginal, so each positive-test expectation in~\eqref{eq_frame} can only increase. We therefore take $p>0$ and put $y_i=\sqrt{3q_i/p}$ for $1\le i\le3$. Then $\sum_i y_i^2=3$. On $0\le y\le\sqrt3$ define
\bb
s(y)&=1-0.0888(1-y^2/3),& A_*(y)&=0.237848y+0.0444(1-y^2/3),\\
x(y)&=0.276+0.05(y-1),& t(y)&=1/3+0.1077(y^2-1),\\
v(y)&=s(y)x(y),& e(y)&=x(y)^2-v(y)^2.
\ee
We have $\NN_q^\dagger(P_i)=s_iP_i$ with $s_i=1-2p+2q_i\ge s(y_i)$ and $a_i\le A_*(y_i)$. For the latter bound, we use $2\sqrt{q_jq_k}\le q_j+q_k$ and $2\sqrt{p(1-p)/3}<0.237848$. We take
\bb
t_i=t(y_i),\qquad b_i=A_*(y_i)+10^{-7}.
\ee
The $t_i$ are positive, sum to one and are at most $1/3+0.2154$. Also $\sum_i y_i\le3$ by Cauchy--Schwarz, so $\sum_i b_i<0.803$.

\paragraph{Eliminating the direction of the Bloch vector.} For an arbitrary positive joint operator $W$ on $BE$, we put $A=V^\dagger W V$ and $C=\Tr_E[W]$. The case $A=0$ is immediate; otherwise, by homogeneity we normalise $\Tr[A]=1$, as in Lemma~\ref{lem_dep}. We write
\bb
A=\tfrac12(\mathds{1}+r\textstyle\sum_i n_iP_i),\qquad
L=\mathds{1}+r\textstyle\sum_i n_i x(y_i)P_i,\qquad
\sum_i n_i^2=1,\quad z=r^2\in[0,1].
\ee
We write $\overline f=\sum_i n_i^2 f(y_i)$, with bars always denoting this weighted average. Since $(\sum_i c_iP_i)^2=(\sum_i c_i^2)\mathds{1}$ for real $c_i$, $L$ is positive definite. We define
\bb
H(z)\coloneqq
\frac{(1-z\overline{x^2})(1+z\overline v)}{1-z\overline{v^2}}.
\ee
By evaluating the two inverses in~\eqref{eq_harm}, we obtain
\bb
H(z)=1+z\overline v-z\overline e\,
\frac{1+z\overline v}{1-z\overline{v^2}}\le\Tr[CL].
\ee
In fact replacing $s_i$ by $s(y_i)$ decreases the numerator and increases the denominator. The other side of the test follows from $\Tr[CL]=\Tr[C]+r\sum_i n_i x(y_i)\Tr[P_iC]$. By weighting coordinate $i$ with $\sqrt{t_i}$ in Cauchy--Schwarz and taking $\tau_z=1+0.016z$, we obtain
\bb
F_t(C)\ge\frac{H(z)^2}{1+z\overline{x^2/t}}
\ge 2\tau_z H(z)-\tau_z^2(1+z\overline{x^2/t}),
\ee
where in the last step we complete a square. The second bound is affine in the averages except for a single fraction.

By subtracting $1+z\overline{A_*}$ from this last expression, we obtain $zG(z)$ with
\bb
G(z)=2\tau_z\overline v-\overline{A_*}
-\tau_z^2\overline{x^2/t}-0.016^2z
-2\tau_z\overline e\,\frac{1+z\overline v}{1-z\overline{v^2}} .
\ee
We need $G(z)\ge10^{-7}$ since $F_b(A)=1+z(\overline{A_*}+10^{-7})$. The function $G$ is concave. Indeed $\overline e\ge0$, $0<v<0.32$, and by expanding the denominator as a geometric series we obtain nonpositive coefficients in every degree at least two. The series converges on a neighbourhood of $[0,1]$. It suffices to check the two endpoints.

\paragraph{Bounding the fraction.} At zero we only need $\overline e$. At one we separate the value at $y=1$ from the variation along the three axes. We put
\bb
R=\frac1{1-v(1)},\quad c=\frac{e(1)}{1-v(1)^2},\quad
U=e-c(1-v^2),\quad V=1+v-R(1-v^2).
\ee
Both $U,V$ vanish at $y=1$. For the coefficient bounds below we use $u=y-1$ and ordinary polynomial multiplication, i.e., $[u^k](fg)=\sum_{\ell=0}^k [u^\ell]f\, [u^{k-\ell}]g$. For $U,V$, the sums of the absolute coefficients are less than $0.015$ and $0.14$, respectively. As $|u|\le1$, we have $|U|\le0.015|u|$ and $|V|\le0.14|u|$. We insert $\overline e=c(1-\overline{v^2})+\overline U$ and $1+\overline v=R(1-\overline{v^2})+\overline V$. Since $(\overline{|u|})^2\le\overline{u^2}$, we get
\bb
\overline e\,\frac{1+\overline v}{1-\overline{v^2}}
=R\overline e+c\overline V+
\frac{\overline U\,\overline V}{1-\overline{v^2}}
\le R\overline e+c\overline V+0.005\,\overline{u^2},
\ee
since $0.015\cdot0.14/(1-0.32^2)<0.005$.

\paragraph{Two polynomial checks.} We put $L_0=e$, $L_1=R e+cV+0.005u^2$. For $j=0,1$, we have $G(j)\ge\overline{H_j/t}$, where
\bb
H_j=t\left(2\tau_jv-A_*-0.016^2j-2\tau_jL_j\right)-\tau_j^2x^2 .
\ee
For reproducibility, we give outward bounds for the coefficients $H_j(1+u)=\sum_{\ell=0}^8 d_\ell u^\ell$, obtained by multiplication using $s=0.9408+0.0592u+0.0296u^2$, $x=0.276+0.05u$ and $t=1/3+0.2154u+0.1077u^2$.
\bb
\begin{array}{c@{\qquad}ccc}
\toprule
j & d_0\text{ exceeds}& |d_1|\text{ is below}&
d_2-\sum_{\ell\ge3}|d_\ell|\text{ exceeds}\\ \midrule
0&0.0019&0.00074&0.009\\
1&0.0000016&0.000013&0.009\\ \bottomrule
\end{array}
\ee
Thus $H_j\ge d_0-|d_1||u|+0.009u^2\ge d_0-|d_1|^2/0.036>10^{-7}$ in both rows. Since $0<t<1$, we obtain the endpoint bounds and hence the lemma.
\end{proof}

\subsection{A neighbourhood of the entire dephasing family}\label{sec_biased}

By applying the same test, we obtain a simple bound when one error is much more likely than the others. Recall that the dephasing channel itself has capacity $1-h_2(q_3)$ \cite{Bennett-error-correction,Devetak-Shor}.

\begin{lemma}\label{cor_biased}
Let $q=(q_0,q_1,q_2,q_3)$ be a probability distribution, with complementary weights $a_i$ defined in~\eqref{pauli_weight_definition}. After relabelling the Pauli axes, suppose
\bb
0\le q_3<1/2,\qquad
q_1+q_2\le\frac{(1-2q_3)^8}{1100}.
\ee
Then $q_0>1/2$ and there are triples $b,t$ with $b_i>a_i$, $0<t_i<1$, $\sum_i b_i\le1$ and $\sum_i t_i=1$ such that, for the dilation~\eqref{asymmetric_pauli_dilation}, \eqref{eq_paulilocal} holds for every $\omega_{BE}\ge0$.
\end{lemma}

\begin{proof}
We first extract a sufficient condition from the preceding calculation. Write $s_i=2(q_0+q_i)-1$ for the eigenvalue determined by $\NN_q^\dagger(P_i)=s_iP_i$. Suppose $0<s_i\le1$ and choose $0\le x_i\le m<1$, $t_i>0$ with $\sum_i t_i=1$. It suffices that, for all three axes,
\bb\label{eq_easy}
B_i\coloneqq2s_i x_i-
\left(\frac1{t_i}+\frac{2(1-s_i^2)}{1-m}\right)x_i^2>a_i .
\ee
Indeed, we repeat the estimate of $H(z)$ with $v_i=s_ix_i$, $e_i=x_i^2-v_i^2$ and $\tau_z=1$. We bound the fraction multiplying $\overline e$ by $(1+m)/(1-m^2)=1/(1-m)$. We therefore obtain $F_t(C)\ge1+z\sum_i n_i^2 B_i$. Also $B_i\le 2x_i-x_i^2/t_i\le t_i$. By choosing $b_i=B_i$, we therefore obtain both positive representations and the strict slack required in~\eqref{eq_paulilocal}.

Let $h=1-2q_3$ and $\epsilon=q_1+q_2$. Since $\epsilon<h/2$, $q_0=(1+h)/2-\epsilon>1/2$. We take
\bb
m=x_3=t_3=1-h^2/4,\qquad
t_1=t_2=h^2/8,\qquad x_1=x_2=h^3/16.
\ee
For $i=1,2$, by Cauchy--Schwarz in~\eqref{pauli_weight_definition} we obtain $a_i\le2\sqrt{\epsilon}$. Since $s_i\ge h-2\epsilon>0$,
\bb
B_i\ge\frac{h^4}{16}-\frac{\epsilon h^3}{4}
\ge h^4\left(\frac1{16}-\frac1{4400}\right)
>\frac{2h^4}{\sqrt{1100}}\ge a_i.
\ee
For the last axis, $s_3=1-2\epsilon$ and $a_3\le\sqrt{1-h^2}+\epsilon\le1-h^2/2+\epsilon$. By using $1-s_3^2\le4\epsilon$ in~\eqref{eq_easy}, we obtain
\bb
B_3-a_3\ge h^2/4-5\epsilon-32\epsilon/h^2
\ge h^2(1/4-37/1100)>0 .
\ee
We have proved~\eqref{eq_easy}. The largest $t_i$ is $m<1$, as required.
\end{proof}

\end{document}